\documentclass{article} 
\usepackage{iclr2027_conference,times}

\usepackage{amsmath,amsfonts,bm}

\def\eqref#1{equation~\ref{#1}}

\def\1{\bm{1}}

\DeclareMathAlphabet{\mathsfit}{\encodingdefault}{\sfdefault}{m}{sl}
\SetMathAlphabet{\mathsfit}{bold}{\encodingdefault}{\sfdefault}{bx}{n}

\usepackage{hyperref}
\usepackage{url}
\usepackage{booktabs}
\usepackage{multirow}
\usepackage{siunitx}
\usepackage{wrapfig}
\usepackage{capt-of}
\usepackage{longtable}
\usepackage{amsmath,amssymb}
\usepackage{needspace}
\usepackage{graphicx}

\title{Agreeing on Allocation: Shared-Prefix\\
Selective Adaptation for Frozen Speech Codecs}

\author{
Shuanglin Li\textsuperscript{1},
Ruxiao Qian\textsuperscript{2},
Yibo Duan\textsuperscript{1},
Xuyang Xing\textsuperscript{1} \&
Sheng Zhao\textsuperscript{1}\\
\textsuperscript{1}Shanghai Longyuan Technology\\
\textsuperscript{2}Xiangjiang Laboratory\\
\texttt{\{lishuanglin,duanyibo,xingxuyang,zhaosheng\}@lyxxkj.com.cn}\\
\texttt{ruxiaoqian@gmail.com}
}

\iclrfinalcopy
\begin{document}
\raggedbottom

\maketitle

\begin{abstract}
Neural speech codecs typically allocate a uniform code budget across all frames. Adaptive frame-wise allocation can improve coding efficiency but often requires retraining or extra signaling. We introduce Agreeing on Allocation, an offline post-hoc method that distributes a fixed code budget across frames of an utterance in frozen codecs. Using the mandatory first-stage residual vector quantization (RVQ) codes as a shared prefix, the encoder and decoder independently recover the same budget-constrained stage assignment without frame-wise signaling. However, agreement alone does not ensure better reconstruction. We therefore add selective deployment, in which the encoder compares proposed and reference reconstructions at the same budget using fidelity and perceptual criteria and signals only an utterance-level choice. On held-out data, we report pointwise upper confidence bounds on unconditional cluster-level PESQ-drop risk relative to the reference, conservatively counting accepted clips with failed PESQ scoring as possible drops. Objective evaluations show codec-dependent quality gains at matched budgets, while a descriptive listening study evaluates ungated proposals rather than the deployed selective policy. Selective deployment reduces observed cluster-level PESQ-drop events relative to always deploying the proposal.
Our code is available at
\mbox{\url{https://github.com/ShuanglinLi/Agreeing-on-Allocation}.}
\end{abstract}

\section{Introduction}

Efficient speech coding depends on how the available bit budget
is allocated across the signal~\citep{shoham1988bitallocation}.
Adaptive allocation can improve reconstruction, but communicating
the allocation consumes part of that budget~\citep{brandenburg1994mpeg}.
This raises the question of whether useful allocations can be
derived from information already shared by the encoder and decoder,
without explicit allocation signaling.

Neural speech codecs such as SoundStream and
DAC~\citep{zeghidour2021soundstream,kumar2023dac}
use residual vector quantization (RVQ) to represent each frame
with discrete codes from successive stages.
They support different rates by varying the number of active
RVQ stages, typically using the same number at every frame
within an operating point.
This uniform allocation can be inefficient because the benefit
of additional stages varies across
frames~\citep{chae2025vrvq,zhao2026bamu}.
VRVQ~\citep{chae2025vrvq} learns frame-wise allocation jointly
with the codec. When codec replacement is feasible,
TF-Codec~\citep{jiang2023tfcodec} offers an end-to-end approach
to low-latency speech coding. We instead study offline settings such as
batch archival of call-center recordings, where both endpoints
can update bitstream handling but must retain the existing codec.
We train only the allocation modules to redistribute a fixed RVQ
budget across frames within each utterance, keeping the pretrained
encoder, decoder, and RVQ codebooks frozen.

When the number of active RVQ stages varies across frames,
the decoder needs the allocation to parse later-stage codes.
Post-hoc methods such as BAMU~\citep{zhao2026bamu} use
encoder-side representations to estimate allocation utilities
and transmit the resulting allocation through a compressed map.
Avoiding this signaling requires both sides to derive the same
allocation from shared information.
Yet later RVQ stages encode information left unresolved by
earlier stages~\citep{zeghidour2021soundstream,kumar2023dac},
so their benefits may be harder to predict from a shared
coarse representation than from richer encoder-side features.
The question is how much allocation benefit can be retained
under this information constraint.

Encoder--decoder agreement does not ensure that a learned
allocation improves reconstruction over the same-budget reference.
Inaccurate utility estimates can cause quality regressions
on individual inputs.
Selective prediction~\citep{chow1970reject,geifman2019selectivenet}
and learning to defer~\citep{mozannar2020defer} motivate choosing
between a learned proposal and a reference policy rather than
deploying the proposal unconditionally.
However, the quality criterion used to assess regressions may
not be directly observable at deployment.
Available fidelity and perceptual indicators can mis-rank
the reconstructions, leaving residual risk that requires
separate evaluation.

We introduce Agreeing on Allocation for frozen RVQ codecs.
The mandatory first-stage RVQ codes
of the entire utterance
form a shared prefix from which both sides estimate
additional-stage utilities and independently
recover the same allocation through deterministic
budget-constrained optimization, without a frame-wise map.
The decoder buffers the full prefix
before using the recovered allocation to parse the later-stage codes.
The encoder compares the proposed and same-budget reference
reconstructions using fidelity and perceptual criteria,
deploying the proposal only when both criteria pass and
otherwise retaining the reference.
Only an utterance-level choice is signaled.

Our contributions are twofold:
\begin{itemize}
    \item \textbf{Shared-prefix allocation.}
    We enable fixed-budget frame-wise reallocation in frozen
    RVQ codecs using mandatory first-stage codes, without
    transmitting an allocation map.

    \item \textbf{Selective deployment and risk evaluation.}
    We combine proposal selection with same-budget reference fallback and report pointwise upper confidence bounds on the fixed policy's unconditional cluster-level PESQ-drop risk~\citep{clopper1934confidence}. On held-out confirmation data not used to retune the policy, we conservatively count accepted clips with failed PESQ scoring as possible drops.
\end{itemize}

At fixed code budgets, the ungated proposal yields codec-dependent gains on objective metrics. We also compare it with the reference in a descriptive listening study. On held-out confirmation cohorts, selective deployment preserves positive mean PESQ gains over the
reference while producing fewer cluster-level PESQ-drop events than always using the proposal.
Coordination experiments quantify the trade-off among reconstruction quality, signaling overhead, and decoder-side computation.

\section{Related Work}
\label{sec:related_work}

\paragraph{Neural audio codecs.}
Classical multistage vector quantization and embedded speech coding established progressive refinement across coding layers~\citep{juang1982msvq,ramprashad2000embedded}. Neural codecs such as SoundStream and DAC~\citep{zeghidour2021soundstream,kumar2023dac} use residual vector quantization (RVQ) for coarse-to-fine reconstruction, with quantizer dropout supporting multiple rates through different numbers of active RVQ stages. At a given operating point, these codecs typically use a uniform number of RVQ stages across frames. EnCodec's language-model-based entropy coder~\citep{defossez2023encodec} reduces the bits needed to transmit a given RVQ index sequence without altering the reconstruction decoded from that sequence. We instead learn an allocator that redistributes a fixed code budget while keeping the encoder, decoder, and RVQ codebooks frozen. Fixing the index count isolates the effect of reallocation on reconstruction; a rate--distortion comparison against entropy coding would instead need to match the actual number of transmitted bits rather than the number of indices.

\paragraph{Adaptive allocation and coordination.}
Content-dependent rate allocation is well established in
perceptual audio coding~\citep{johnston1988perceptual} and
learned image compression~\citep{balle2018hyperprior}.
VRVQ jointly learns frame-wise RVQ stage counts with the
codec~\citep{chae2025vrvq}, with a noise-robust extension
targeting allocation under noisy inputs~\citep{chae2025noisevrvq}.
BAMU performs post-hoc utility-based allocation for frozen
codecs but transmits a compressed depth map~\citep{zhao2026bamu},
whereas Gogo allocates token budgets to coarse-to-fine
groups~\citep{chen2026gogo}.
Other approaches vary temporal resolution through frame
selection, merging, or clustering~\citep{zhang2025tfc,
wang2025codecslime,li2026flexicodec,zheng2025varstok}.

Coordination can rely on explicit side information, including
keep masks~\citep{sohn2026dtmcodec}, segment
lengths~\citep{bralios2026elastictime}, and
durations~\citep{zheng2025varstok}.
UniStream~\citep{zhao2026unistream} instead recovers
expert-codebook routing from previously decoded quantized
states without transmitting expert identifiers, but jointly
trains a streaming codec.
Our method performs post-hoc frame-wise RVQ stage allocation
in frozen codecs, recovering both proposal and reference
allocations from mandatory first-stage codes, the budget,
and identical fixed parameters without an allocation map.

\paragraph{Reliability and selective deployment.}
Selective prediction allows abstention on selected
inputs~\citep{chow1970reject,geifman2019selectivenet},
while learning to defer routes inputs to another predictor,
including through post-hoc deferral for a fixed
model~\citep{mozannar2020defer,narasimhan2022posthoc}.
Risk-controlling prediction sets, Learn then Test, and
Conformal Risk Control use calibration data to obtain
risk guarantees under their respective
assumptions~\citep{bates2021rcps,angelopoulos2022ltt,
angelopoulos2024crc}.
Selective Conformal Risk Control addresses risk over
accepted predictions~\citep{xu2025scrc}.

Our setting uses reference fallback rather than abstention,
retaining a reconstruction for every input at the same code
budget.
Instead of calibrating a policy to meet a target risk,
we evaluate a selection rule fixed independently of the
risk-evaluation data.
Held-out utterance clusters provide a finite-sample upper
confidence bound on the probability of a predefined
quality drop, measured over all clusters rather than
conditional on acceptance (Section~\ref{sec:risk}).

\begin{figure*}[t]
    \centering
    \includegraphics[width=\textwidth]{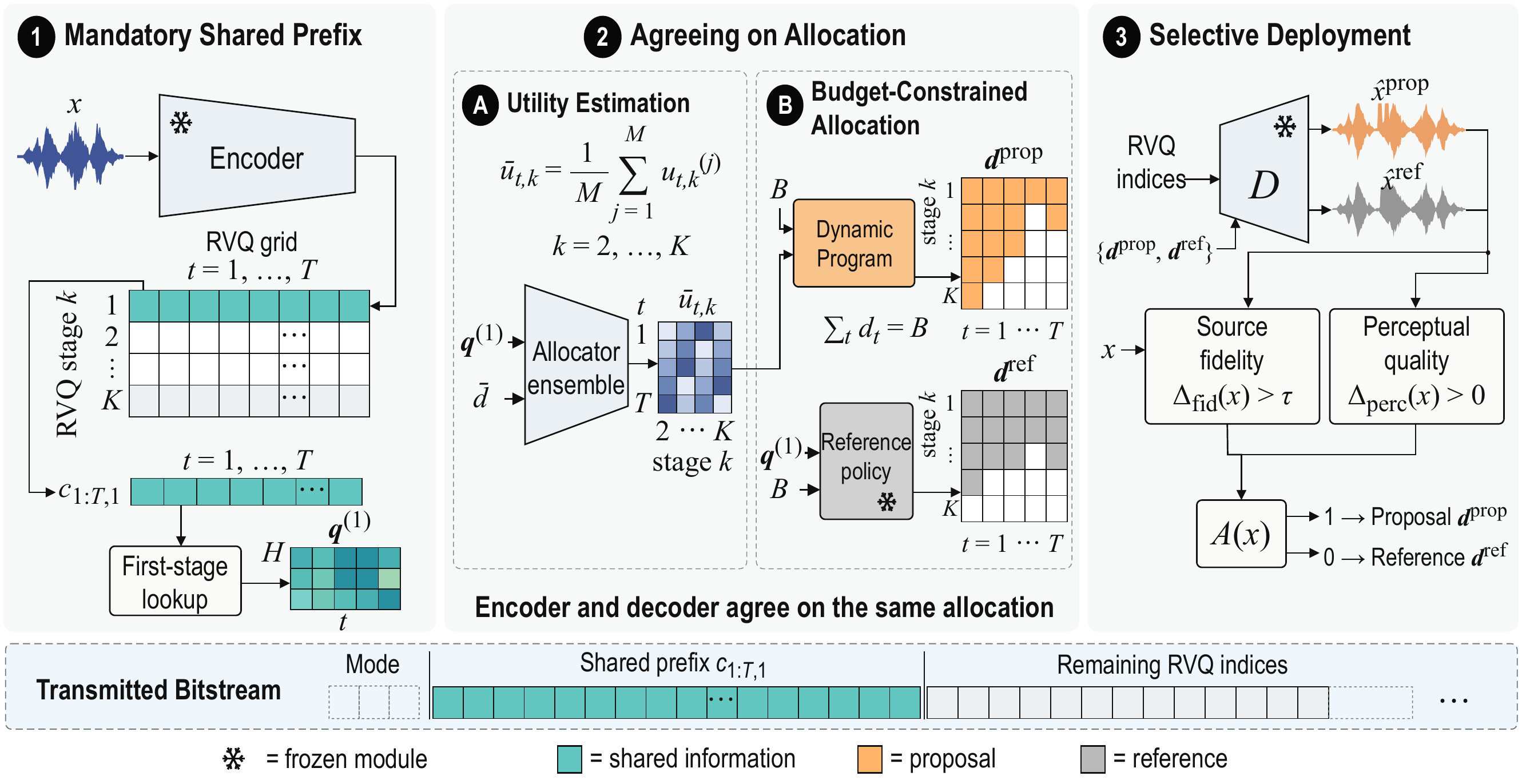}
    \caption{
        Overview of Agreeing on Allocation.
        Mandatory first-stage RVQ codes provide a shared prefix
        for utility estimation and deterministic allocation
        under a fixed code budget.
        The encoder and decoder recover identical allocations
        without a frame-wise map.
        The encoder compares proposal and reference reconstructions
        using fidelity and perceptual criteria, conveying its
        choice through an utterance-level mode.
    }
    \label{fig:overview}
\end{figure*}

\section{Method}
\label{sec:method}

Figure~\ref{fig:overview} summarizes the proposed method. We formulate the offline utterance-level allocation problem, describe shared-prefix utility estimation, budget-constrained optimization, and encoder--decoder coordination, then introduce selective deployment and evaluate the fixed policy's quality-drop risk.

\subsection{Problem Formulation}
\label{sec:method_setup}

We consider a frozen neural codec with encoder \(E\), decoder \(D\),
and \(K\) RVQ stages.
Given a mono waveform $x\in\mathbb R^L$ of $L$ samples, the encoder produces
a latent representation $E(x)\in\mathbb R^{H\times T}$,
where $H$ is the number of channels and $T$ is the number of frames,
with the batch dimension omitted for simplicity. For frame \(t\in\{1,\ldots,T\}\) and stage
\(k\in\{1,\ldots,K\}\), let \(c_{t,k}\) denote the integer code index. We denote the corresponding RVQ embedding after any output
projection by $e_k(c_{t,k})\in\mathbb R^H$. An allocation \(\mathbf d=(d_1,\ldots,d_T)\) retains the first
\(d_t\in\{1,\ldots,K\}\) RVQ stages at frame \(t\), yielding
\begin{equation}
    \widetilde z_t(\mathbf d)
    =
    \sum_{k=1}^{d_t} e_k(c_{t,k}),
    \qquad
    \widehat x_{\mathbf d}
    =
    D\!\left(\widetilde z_{1:T}(\mathbf d)\right).
    \label{eq:rvq_reconstruction}
\end{equation}
Here, \(\widetilde z_{1:T}(\mathbf d)\in\mathbb R^{H\times T}\)
stacks the frame vectors as columns.
For an integer budget \(B\) counting transmitted RVQ indices, with
\(T\le B\le TK\), the feasible allocations are
\begin{equation}
    \mathcal D(B)
    =
    \left\{
        \mathbf d\in\{1,\ldots,K\}^{T}
        :
        \sum_{t=1}^{T} d_t=B
    \right\},
    \qquad
    \bar d=\frac{B}{T},
    \label{eq:feasible_schedules}
\end{equation}
where \(\bar d\) is the mean number of active stages per frame. Since $d_t\geq1$ for every frame, the first-stage indices
$c_{1:T,1}$ are always transmitted as part of the reconstruction
payload and are therefore available to both the encoder and decoder.
These indices form the shared prefix used for allocation.

At each budget $B$, let $d^{\mathrm{ref}} \in \mathcal{D}(B)$
denote the allocation produced by a fixed codec-specific reference
policy, denoted by Ref. Unlike the uniform-depth CBR baseline, Ref
uses a separately fitted codec-specific reference cost predictor
that is frozen during training and inference of the proposed allocator.
We construct a proposal $d^{\mathrm{prop}} \in \mathcal{D}(B)$ by
learning corrections to these reference utility scores, aiming to
improve reconstruction quality at the same budget. To avoid frame-wise
signaling, both allocations must be independently recoverable at the
encoder and decoder from the shared prefix, the budget $B$, and
identical fixed parameters. The codec-specific reference policies are detailed in
Appendix~\ref{app:reference_allocator}.

\subsection{Shared-Prefix Allocation}
\label{sec:allocation}

From the shared first-stage indices $c_{1:T,1}$, the encoder
and decoder reconstruct the first-stage quantized latent
\begin{equation}
q_t^{(1)} = e_1(c_{t,1}),
\qquad
\mathbf q^{(1)}
=
[q_1^{(1)},\ldots,q_T^{(1)}]
\in\mathbb R^{H\times T}.
\label{eq:shared_prefix_representation}
\end{equation}
Given $\mathbf q^{(1)}$ and the operating point $\bar d$,
we compute fixed marginal reference scores
$u^{\mathrm{ref}}_{t,k}$ for $k=2,\ldots,K$.
Each of $M$ independently trained budget-conditioned temporal
convolutional allocators $a_{\theta_j}$ takes
$(\mathbf q^{(1)},\bar d)$ as input and predicts a bounded
correction $\Delta u^{(j)}_{t,k}$:
\begin{equation}
u^{(j)}_{t,k}
=
u^{\mathrm{ref}}_{t,k}+\Delta u^{(j)}_{t,k},
\qquad
j=1,\ldots,M,\quad k=2,\ldots,K.
\label{eq:corrected_utility}
\end{equation}
We average the corrected utilities across models:
\begin{equation}
\bar u_{t,k}
=
\frac{1}{M}\sum_{j=1}^{M}u^{(j)}_{t,k}.
\label{eq:ensemble_utility}
\end{equation}
The proposed allocation is
\begin{equation}
\mathbf d^{\mathrm{prop}}
=
\arg\max_{\mathbf d\in\mathcal D(B)}
\left[
\sum_{t=1}^{T}\sum_{k=2}^{d_t}\bar u_{t,k}
-
\lambda\sum_{t=2}^{T}|d_t-d_{t-1}|
\right],
\label{eq:allocation_solver}
\end{equation}
where $\lambda\geq0$ penalizes changes in RVQ stage count
between adjacent frames.
We solve Eq.~(\ref{eq:allocation_solver}) exactly by dynamic
programming under budget $B$. Our experiments use a dense solver with
$O(TBK^2)$ time complexity. For the absolute depth-change penalty
in Eq.~(6), two sweeps over the depth states at each previous
budget compute the same transition maxima in exact arithmetic,
reducing the DP time complexity to $O(TBK)$ without changing
the objective or the budget constraint.

Each allocator is trained using quality scores of complete
candidate allocations rather than directly observed stage-level
gains.
Omitting the model index $j$, the predicted score of a candidate
$\mathbf d\in\mathcal D(B)$ is
\begin{equation}
s_\theta(\mathbf d)
=
\sum_{t=1}^{T}\sum_{k=2}^{d_t}u_{t,k}.
\label{eq:path_score}
\end{equation}
The first-stage term is omitted because it is constant across candidates for a given input. With the codec frozen, candidate reconstructions are scored against clean training targets using a fixed quality metric. The allocator is trained with listwise ranking and regression losses, with predicted and target scores normalized across candidates for each input. The additive score is a surrogate for comparing complete allocations rather than an exact decomposition of reconstruction quality, and the smoothness term in Eq.~(\ref{eq:allocation_solver}) is applied only during allocation. Appendices~\ref{app:reference_allocator} and
\ref{app:training_optimization} provide details of the reference policy, allocator training, and dynamic-programming optimization.

\subsection{Encoder--Decoder Coordination}
\label{sec:coordination}

The decoder must recover the frame-wise allocation before parsing
later-stage RVQ indices. We therefore transmit all first-stage
indices $c_{1:T,1}$ before the later-stage payload. With the frame
count $T$ and operating point $\bar d$ in the header, the decoder
reconstructs $q^{(1)}$ and obtains $B=T\bar d$ without knowing the
allocation.
The decoder therefore waits for the full
$T$-frame prefix before recovering the allocation; $\bar d$ sets
the average RVQ depth, not the number of frames it must buffer.

An utterance-level mode in the header identifies the selected
allocation.
In proposal mode, the decoder evaluates the fixed allocator
ensemble on $(\mathbf q^{(1)},\bar d)$ and solves
Eq.~(\ref{eq:allocation_solver}).
In reference mode, it applies the fixed codec-specific policy
to the same shared inputs.
The recovered depth $d_t$ specifies how many later-stage
indices ($d_t-1$) to read for frame $t$, removing the need
for a frame-wise allocation map.

Both sides use identical fixed parameters and deterministic
procedures for shared-prefix reconstruction, utility evaluation,
and allocation, including tie-breaking.
Under these conditions, the shared prefix, budget, and mode
uniquely determine the allocation at both ends
(Appendix~\ref{app:coordination}).
Agreement ensures consistent parsing, but not better
reconstruction, motivating selective deployment.

\subsection{Selective Deployment}
\label{sec:selection}

At the encoder, the frozen decoder reconstructs
$\widehat x_{\mathbf d^{\mathrm{prop}}}$ and
$\widehat x_{\mathbf d^{\mathrm{ref}}}$ at the same code budget.
We compare their fidelity to the codec input $x$ and their
predicted perceptual quality.
Let $\Delta_{\mathrm{fid}}(x)$ denote the reference-minus-proposal
difference in multi-resolution Mel distortion relative to $x$,
normalized by a fixed positive scale for the operating point.
Let $\Delta_{\mathrm{perc}}(x)$ denote the proposal-minus-reference
difference in UTMOS~\citep{saeki2022utmos}, a no-reference perceptual quality score.
Both are positive when they favor the proposal.
For each operating point, we fix a threshold $\tau\geq0$
and accept the proposal only when both criteria pass:
\begin{equation}
A(x)
=
\mathbf 1
\left[
\Delta_{\mathrm{fid}}(x)>\tau
\;\land\;
\Delta_{\mathrm{perc}}(x)>0
\right].
\label{eq:selection_rule}
\end{equation}
Setting $\tau=+\infty$ always selects the reference.
The deployed allocation is
\begin{equation}
\mathbf d^{\mathrm{out}}(x)
=
\begin{cases}
\mathbf d^{\mathrm{prop}}(x), & A(x)=1,\\
\mathbf d^{\mathrm{ref}}(x),  & A(x)=0.
\end{cases}
\label{eq:final_allocation}
\end{equation}
The encoder signals $A(x)$ through the utterance-level mode,
and the decoder recovers the selected allocation as described
in Section~\ref{sec:coordination}.
Score definitions, normalization, and threshold selection
are detailed in Appendix~\ref{app:selection}.

\subsection{Quality-Drop Risk Evaluation}
\label{sec:risk}

Selection does not require clean targets; risk evaluation does.
For a fixed codec and operating point, let $y\in\mathbb R^L$
be the clean target associated with input $x$, and let
$Q(y,\widehat x)$ be a prespecified reference-based quality
metric for which larger values indicate better quality.
For a prespecified margin $m>0$, define
\begin{equation}
\mathcal E(x,y)
=
\mathbf 1
\left[
A(x)=1
\;\land\;
Q\!\left(y,\widehat x_{\mathbf d^{\mathrm{prop}}}\right)
-
Q\!\left(y,\widehat x_{\mathbf d^{\mathrm{ref}}}\right)
< -m
\right].
\label{eq:regression_event}
\end{equation}
This event occurs when an accepted proposal loses more than
$m$ in quality relative to the reference.

Versions of the same utterance under predefined acoustic
conditions $\mathcal C$ form a speech cluster
$Z=\{(x_\ell,y_\ell)\}_{\ell\in\mathcal C}$.
Selection is applied separately to each input, and a cluster
incurs an event if any condition does:
\begin{equation}
\mathcal E_{\mathrm{cl}}(Z)
=
\max_{\ell\in\mathcal C}\mathcal E(x_\ell,y_\ell).
\label{eq:cluster_regression_event}
\end{equation}
For the target cluster distribution $\mathcal P_{\mathrm{cl}}$,
the population risk is
\begin{equation}
R
=
\Pr_{Z\sim\mathcal P_{\mathrm{cl}}}
\left[\mathcal E_{\mathrm{cl}}(Z)=1\right].
\label{eq:population_risk}
\end{equation}
This risk is measured over all clusters, not conditional
on proposal acceptance.

The deployment policy and event definition are fixed
independently of the evaluation data.
Let $Z_1,\ldots,Z_n$ be i.i.d.\ draws from
$\mathcal P_{\mathrm{cl}}$, and let
$r=\sum_{i=1}^{n}\mathcal E_{\mathrm{cl}}(Z_i)$
count clusters with an event.
For $\delta\in(0,1)$, the one-sided Clopper--Pearson
upper confidence bound~\citep{clopper1934confidence} is
\begin{equation}
U_{\mathrm{CP}}(r,n,\delta)
=
\begin{cases}
\mathrm{Beta}^{-1}(1-\delta; r+1,n-r), & r<n,\\
1, & r=n,
\end{cases}
\label{eq:cp_bound}
\end{equation}
where $\mathrm{Beta}^{-1}(p;\alpha,\beta)$ is the
$p$-quantile of the beta distribution with shape parameters
$\alpha$ and $\beta$.
Under these assumptions,
\begin{equation}
\Pr\left[R\leq U_{\mathrm{CP}}(r,n,\delta)\right]
\geq 1-\delta,
\end{equation}
with probability over draws of the evaluation clusters.
When a PESQ pair cannot be scored for
an accepted clip, we allow that clip to contribute a drop.
The resulting conservative cluster count $r_{\mathrm{cons}}$
is at least $r$, the count that would be obtained if all pairs
could be scored. Since $U_{\mathrm{CP}}$ is nondecreasing in
the event count, substituting $r_{\mathrm{cons}}$ for $r$
preserves the pointwise coverage under the same assumptions.
Cluster construction, evaluation splits, and bound computation
are detailed in Appendix~\ref{app:risk}.

\section{Experiments}
\label{sec:experiments}

\subsection{Experimental Setup}
\label{sec:experimental_setup}

\textbf{Data and codecs.}
We use LRAC challenge data~\citep{lrac2025data} for allocator
training, checkpoint selection, and held-out risk evaluation,
and the official LRAC 2025 Track 1 public test set for
coordination and external-baseline evaluation.
We additionally evaluate allocation and selective deployment
on 1,000 LibriSpeech test-clean
utterances~\citep{panayotov2015librispeech}.
Although test-clean shares chapters with
the broader LRAC source pool, we found no shared LibriVox chapter
or reader IDs with the sources used for allocator fitting,
checkpoint selection, or threshold selection. We treat test-clean
as a descriptive benchmark, separate from held-out risk evaluation.
We evaluate frozen DAC~\citep{kumar2023dac},
SpeechTokenizer~\citep{zhang2024speechtokenizer},
and our reproduced PhoenixCodec~\citep{wan2025phoenixcodec}.
Data splits, codec configurations, and resampling procedures
are provided in Appendices~\ref{app:exp_data}
and~\ref{app:exp_implementation}.

\textbf{Operating points and budgets.}
We use $K=8$ RVQ stages with $\bar d\in\{2,4,6\}$ for
DAC and SpeechTokenizer, and $K=6$ with
$\bar d\in\{2,3,4,5\}$ for PhoenixCodec.
Proposal averages utilities from three independently seeded
allocators ($M=3$), with $\lambda=0.1$.
Table~\ref{tab:fixed_budget_reallocation} matches exactly
$B=T\bar d$ RVQ indices per utterance and codec.
Coordination comparisons instead match total transmitted bits,
including RVQ payload, allocation signaling, and serialization
overhead.
Training settings, including optimizer and checkpoint selection,
and bit accounting are detailed in
Appendix~\ref{app:exp_implementation}.

\textbf{Baselines and controls.}
CBR uses a uniform RVQ depth at the requested operating point.
Ref uses the frozen codec-specific reference policy described in
Section~\ref{sec:method_setup}. Proposal uses the learned shared-prefix allocation without selective deployment, while Selective chooses between Proposal and Ref using the selection rule in Section~\ref{sec:selection}. Our BAMU~\citep{zhao2026bamu} implementation and Gogo-based SP-Count~\citep{chen2026gogo} test alternative allocation strategies. Encoder-LoRA~\citep{hu2022lora} tests encoder adaptation with RVQ and decoder frozen; VRVQ~\citep{chae2025vrvq} tests jointly trained
variable-rate coding on a matched backbone.
FlexiCodec provides supplementary system-level context.
Protocols and implementation differences appear in
Section~\ref{sec:external_baselines} and
Appendices~\ref{app:external_baselines}
and~\ref{app:encoder_lora}.
Random@Acceptance uses 1,000 matched-count draws;
single-criterion selectors isolate the two gates.
Compressed-Map tests explicit signaling with the same
utility predictor but a different solver
(Appendix~\ref{app:coordination_results}).

\textbf{Metrics and statistics.}
Main results report PESQ~\citep{rix2001pesq},
ViSQOL~\citep{chinen2020visqol}, and listening scores. PESQ is training-aligned and UTMOS is selection-aligned,
so neither alone establishes perceptual improvement.
Test-clean contrasts use pointwise 95\% paired
speaker-bootstrap intervals; external protocols and their
resampling units are specified in the appendix.
Held-out evaluation follows Section~\ref{sec:risk},
with PESQ margin $m=0.05$ and policies fixed without
using the confirmation outcomes.
We report cluster event counts, pointwise one-sided 95\%
Clopper--Pearson upper bounds, and input-level acceptance.
All six objective metrics, preprocessing, and statistical
procedures are detailed in Appendix~\ref{app:exp_selectors}.

\subsection{Fixed-Budget Reallocation}
\label{sec:fixed_budget_reallocation}

\begin{table}[!tb]
\centering
\caption{Proposal gains on 1,000 LibriSpeech test-clean
utterances at matched RVQ-index budgets, without selective
deployment. Positive values favor Proposal.}
\label{tab:fixed_budget_reallocation}
\begingroup
\small
\renewcommand{\arraystretch}{1.0}
\setlength{\tabcolsep}{3pt}
\sisetup{table-number-alignment=center}
\begin{tabular*}{\linewidth}{
@{\extracolsep{\fill}}
l c
S[table-format=-1.3]
S[table-format=-1.3]
@{\hspace{1.2em}}
S[table-format=-1.3]
S[table-format=-1.3]
@{}
}
\toprule
\multirow{2}{*}{Codec}
& \multirow{2}{*}{$\bar d$}
& \multicolumn{2}{c}{Proposal $-$ CBR}
& \multicolumn{2}{c}{Proposal $-$ Ref} \\
\cmidrule(lr){3-4}\cmidrule(l){5-6}
& & {PESQ} & {ViSQOL} & {PESQ} & {ViSQOL} \\
\midrule
\multirow{3}{*}{DAC}
& 2 & 0.166 & 0.117 & 0.072 & 0.051 \\
& 4 & 0.130 & 0.070 & 0.034 & 0.022 \\
& 6 & 0.063 & 0.008 & 0.053 & 0.008 \\
\midrule[0.3pt]
\multirow{3}{*}{SpeechTokenizer}
& 2 & 0.129 & 0.176 & 0.028 & 0.035 \\
& 4 & 0.086 & 0.159 & 0.023 & 0.045 \\
& 6 & 0.015 & 0.033 & 0.006 & 0.004 \\
\midrule[0.3pt]
\multirow{4}{*}{PhoenixCodec}
& 2 & 0.181 & 0.379 & 0.043 &  0.018 \\
& 3 & 0.202 & 0.369 & 0.039 & -0.009 \\
& 4 & 0.122 & 0.142 & 0.021 & -0.007 \\
& 5 & 0.045 & 0.061 & 0.007 & -0.010 \\
\bottomrule
\end{tabular*}
\endgroup
\end{table}

We compare Proposal with CBR and the codec-specific Ref at exactly $B=T\bar d$ RVQ indices per utterance.
This test-clean benchmark is descriptive and separate from held-out risk evaluation (Section~\ref{sec:experimental_setup}).
Across the ten settings in Table~\ref{tab:fixed_budget_reallocation},
Proposal improves mean PESQ and ViSQOL over CBR and mean
PESQ over Ref. For Proposal versus CBR, pointwise 95\%
paired speaker-bootstrap intervals lie above zero in all ten settings
for PESQ and in nine of ten for ViSQOL. For DAC and SpeechTokenizer at $\bar d\in\{2,4\}$, gains over Ref hold for both metrics, with pointwise 95\% paired speaker-bootstrap intervals excluding zero. Ref and Proposal use the same exact-budget dynamic program in Table~\ref{tab:fixed_budget_reallocation}. For DAC at $\bar d=4$ on test-clean, Ref improves mean PESQ over CBR by 0.0965, and Proposal adds 0.0340 over Ref. In a separate check on 1,000 LRAC public-test inputs at the same DAC operating point, setting the learned correction to zero reproduced every Ref depth sequence.

The gains remain codec- and metric-dependent.
PhoenixCodec's PESQ gain over Ref decreases with budget,
while its ViSQOL changes are negative at $\bar d\in\{3,4,5\}$.
At $\bar d=6$, the ViSQOL interval includes zero for DAC,
as do both metric intervals for SpeechTokenizer. Thus, the Proposal provides additional gains over Ref in several settings, but the improvements are not uniform across codecs or quality metrics. Six-metric Proposal--Ref contrasts and pointwise intervals appear in Appendix~\ref{app:fixed_budget_results}. On the clean views of the held-out confirmation set (1,021 valid pairs per setting), the pointwise 95\% paired cluster-bootstrap intervals for the ungated Proposal's PESQ gain over Ref lie above zero in eight of ten settings. The exceptions are SpeechTokenizer at $\bar d\in\{4,6\}$. Table~\ref{tab:app_heldout_allocation} in Appendix~\ref{app:fixed_budget_results} reports this PESQ-only analysis on reserved clips by operating point, rather than a full-utterance replication of Table~\ref{tab:fixed_budget_reallocation}.

\subsection{Comparison with Alternative Adaptation Methods}
\label{sec:external_baselines}

Table~\ref{tab:external_compact} compares encoder adaptation,
utility-based allocation, and jointly trained variable-rate
coding under their respective budget-matching protocols.

\begin{table}[tb]
\centering
\caption{Alternative adaptation comparisons.
(a) Matched bytes at $\bar d=4$: LoRA PESQ differences on test-clean and DAC scores on LRAC public test; LoRA and BAMU entries average three runs. (b) LRAC matched-backbone PESQ differences using a separate
spectral-supervised controller, with signaling-inclusive
rates and interpolated VRVQ scores. Differences are first minus second.}
\label{tab:external_compact}
\begingroup
\small
\setlength{\tabcolsep}{3pt}

\begin{minipage}[t]{0.55\linewidth}
\vspace{0pt}
\centering
\textbf{(a) Encoder adaptation and allocation}\par
\smallskip
\renewcommand{\arraystretch}{1.05}
\begin{tabular*}{\linewidth}{
@{\extracolsep{\fill}}ccc@{}
}
\toprule
Codec & LoRA $-$ Prop. & LoRA $-$ Sel. \\
\midrule
DAC             & -0.1287 & -0.1043 \\
SpeechTokenizer & +0.0891 & +0.1031 \\
PhoenixCodec    & -0.1869 & -0.1682 \\
\midrule
Method & PESQ & ViSQOL \\
\midrule
BAMU (reproduced) & 2.0531 & 2.6431 \\
Shared-Prefix    & 2.1379 & 2.6690 \\
\bottomrule
\end{tabular*}
\end{minipage}
\hfill
\begin{minipage}[t]{0.42\linewidth}
\vspace{0pt}
\centering
\textbf{(b) Variable-rate coding}\par
\smallskip
\renewcommand{\arraystretch}{1.55}
\begin{tabular*}{\linewidth}{
@{\extracolsep{\fill}}ccc@{}
}
\toprule
& \multicolumn{2}{c}{Post-hoc minus} \\
\cmidrule(lr){2-3}
Rate (kbps) & CBR & VRVQ \\
\midrule
1.5405 & +0.0558 & +0.2429 \\
3.0417 & +0.0015 & +0.0748 \\
4.5437 & -0.0057 & -0.0016 \\
\bottomrule
\end{tabular*}
\end{minipage}

\endgroup
\end{table}

\paragraph{Allocation versus encoder adaptation.}
Shared-Prefix exceeds all three BAMU runs under our matched-data protocol, with PESQ/ViSQOL of 2.1379/2.6690 versus BAMU averages of 2.0531/2.6431. It also avoids a transmitted allocation map, although differences in supervision and optimization prevent isolating the effect of signaling removal.

Encoder-LoRA adapts the sender while retaining the
original RVQ codebooks and decoder.
It trails Selective on DAC and PhoenixCodec but leads
on SpeechTokenizer at every tested rate.
At $\bar d=4$, its PESQ differences from Selective are
$-0.1043$, $-0.1682$, and $+0.1031$, respectively.
The same ordering holds against ungated Proposal,
so it is not solely an effect of reference fallback.
These results support allocation as an alternative
when codec weights must remain fixed, not universal
superiority over encoder adaptation.

The Gogo-based SP-Count control also trails Proposal
in raw PESQ gain at all three DAC rates, although
it is slightly better after gating at $\bar d=2$.
This motivates evaluating allocation and selection
separately: a pre-gating advantage need not persist
afterward. Implementation differences, all LoRA
operating points, and seed variability appear in
Appendices~\ref{app:external_baselines}
and~\ref{app:encoder_lora}.

\paragraph{Jointly trained variable-rate coding.}
The paired 24-kHz CBR/VRVQ backbones test shared-prefix
adaptation beyond the main pretrained codecs.
At the two lower measured bitrates
including map overhead, a separate spectral-supervised post-hoc
controller improves mean PESQ over paired CBR by 0.0558 and
0.0015, compared with 0.2429 and 0.0748 over rate-interpolated
VRVQ. At the highest rate, the differences are $-0.0057$
against CBR and $-0.0016$ against VRVQ; the paired interval
for the VRVQ comparison includes zero.

At the lowest rate, adapted VRVQ scores
0.1871 PESQ points below paired CBR, explaining most of the
post-hoc controller's lead over VRVQ. This comparison uses
interpolated VRVQ scores and a separate controller, so it neither
isolates training, allocation, and signaling effects nor ranks
the published systems.
Protocols, intervals, and FlexiCodec results appear in
Appendix~\ref{app:external_baselines}.

\paragraph{Coordination at matched bytes.}
On 1,000 LRAC public-test inputs
(DAC, $\bar d=4$), we fix the predictor, switching penalty,
and sender-side exact-budget DP. At equal serialized bytes
per input, the RLE map leaves room for fewer indices.
Map-free Proposal gains 0.0141 PESQ and 0.0114 ViSQOL over
the RLE-map arm (Table~\ref{tab:app_dac_same_solver} in
Appendix~\ref{app:coordination_results}). Median receiver
coordination takes 422\,ms for Proposal, 411\,ms for Ref fallback,
and 3.4\,ms for RLE-map, excluding buffering and waveform decoding.

\paragraph{Selective versus BAMU and CBR.}
In a separate matched-byte comparison on
the same inputs, Selective improves mean PESQ by 0.0599 over our
three-run BAMU reproduction and by 0.0829 over CBR (Table~\ref{tab:app_selective_bamu} in
Appendix~\ref{app:external_baselines}). It accepts
76 of 1,000 inputs and improves mean PESQ over Ref by 0.0061,
so the reference policy accounts for most of the gain over CBR.

\paragraph{Entropy coding on a frozen backbone.}
On 1,000 LRAC public-test inputs, we
compare ungated Proposal with uniform-depth CBR on the same frozen
DAC. The CBR baseline uses arithmetic coding with a causal bigram
fitted to DAC training indices. At 1.521\,kbps, Proposal improves
mean PESQ by 0.099 and ViSQOL by 0.065 over the rate-interpolated
baseline. Rates are computed from serialized packets, including
headers. Table~\ref{tab:dac_entropy} in Appendix~\ref{app:external_baselines}
reports all three operating points and their pointwise confidence
intervals.

\subsection{Selective Deployment and Residual Risk}
\label{sec:selective_deployment_risk}

\begin{figure}[!tb]
\centering
\includegraphics[width=\linewidth]{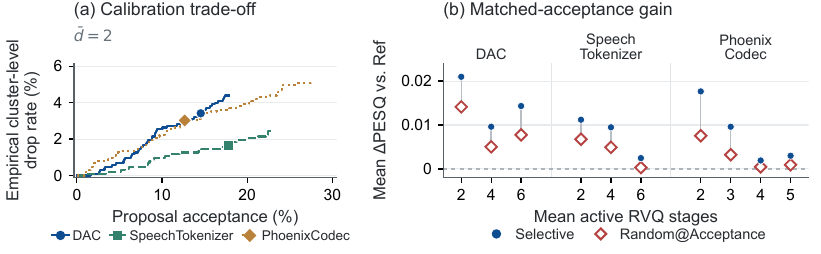}
\caption{Selective deployment.
(a) Calibration sweeps at $\bar d=2$ with the UTMOS gate
fixed; markers denote frozen thresholds.
Rates are empirical, not risk bounds.
(b) Mean PESQ gains over Ref on 1,000 test-clean inputs.
Random@Acceptance averages 1,000 matched-count draws;
segments connect means, not uncertainty limits.}
\label{fig:selective_deployment}
\end{figure}

\paragraph{Selection Beyond Reduced Acceptance.}
Figure~\ref{fig:selective_deployment}(a) shows calibration
acceptance--drop trade-offs for DAC, SpeechTokenizer,
and PhoenixCodec.
Stricter thresholds reduce unconditional event rates
by construction, so this trend alone does not establish
informative selection.
On the descriptive test-clean benchmark, Selective achieves
higher mean PESQ gain than the average random control
at all ten displayed settings with matched acceptance
(Figure~\ref{fig:selective_deployment}(b)).
This supports informed selection beyond reduced proposal
usage alone.
Section~\ref{sec:ablations} separately examines the
contribution of each selection criterion.

\paragraph{Residual Risk Under Frozen Policies.}
On the 1.2-s confirmation clips,
Selective accepts 9.80\%--21.84\% of inputs across the ten
settings in Table~\ref{tab:selective_risk}. Mean recorded
PESQ gains over Ref are 0.002--0.020 across all inputs and
0.024--0.151 among accepted inputs with valid scores.
The margin $m=0.05$ defines a drop event, not a minimum
mean gain.

Counting accepted clips with failed
PESQ scoring as possible drops gives pointwise 95\% upper
bounds of 3.28\%--5.49\% on unconditional cluster-level risk
under the assumptions in Section~\ref{sec:risk}.
These bounds do not describe risk conditional on acceptance.
Among accepted inputs with valid scores, observed drop rates
at $m=0.05$ range from 5.15\% to 11.00\%.
Appendix~\ref{app:risk} details the treatment of failed scores;
Table~\ref{tab:app_confirm_conditional} reports the conditional
rates and denominators at both margins.

\begin{table}[!tb]
\centering
\caption{Frozen-policy confirmation on
1.2-s clips: 1,024 clusters and 3,072 inputs per setting.
At $m=0.05$, Proposal-Only reports recorded drop clusters.
Selective reports a conservative count that treats accepted
clips with failed PESQ scoring as possible drops.
$U_{0.95}$ is the pointwise one-sided 95\% Clopper--Pearson
upper bound based on the conservative count under i.i.d.\ clusters.
Acceptance and recorded mean gain use all inputs; failed
score pairs contribute zero to the recorded gain.
SpeechTokenizer uses the rerun on the original split.
See Appendix~\ref{app:risk}.}
\label{tab:selective_risk}
\begingroup
\small
\renewcommand{\arraystretch}{1.0}
\setlength{\tabcolsep}{3pt}
\sisetup{table-number-alignment=center}
\begin{tabular*}{\linewidth}{
@{\extracolsep{\fill}}
c c
S[table-format=3.0]
S[table-format=1.3]
S[table-format=2.2]
S[table-format=2.0]
S[table-format=1.2]
@{}
}
\toprule
\multirow{2}{*}{Codec}
& \multirow{2}{*}{$\bar d$}
& {Proposal-Only}
& \multicolumn{4}{c}{Selective} \\
\cmidrule(lr){3-3}\cmidrule(l){4-7}
& & {Recorded}
& {$\Delta$PESQ}
& {Accept (\%)}
& {Conservative}
& {$U_{0.95}$ (\%)} \\
\midrule
\multirow{3}{*}{DAC}
& 2 & 363 & 0.008 & 14.58 & 39 & 4.95 \\
& 4 & 272 & 0.004 & 12.76 & 28 & 3.73 \\
& 6 & 280 & 0.004 & 15.23 & 44 & 5.49 \\
\midrule[0.3pt]
\multirow{3}{*}{SpeechTokenizer}
& 2 & 244 & 0.010 & 17.81 & 27 & 3.62 \\
& 4 & 298 & 0.006 & 14.39 & 31 & 4.06 \\
& 6 & 255 & 0.002 &  9.80 & 24 & 3.28 \\
\midrule[0.3pt]
\multirow{4}{*}{PhoenixCodec}
& 2 & 328 & 0.016 & 13.22 & 32 & 4.17 \\
& 3 & 392 & 0.020 & 13.41 & 32 & 4.17 \\
& 4 & 385 & 0.014 &  9.80 & 34 & 4.40 \\
& 5 & 269 & 0.014 & 21.84 & 40 & 5.05 \\
\bottomrule
\end{tabular*}
\endgroup
\end{table}

\Needspace{16\baselineskip}
\subsection{Subjective Evaluation}
\label{sec:subjective_evaluation}

\begin{wrapfigure}{r}{0.43\linewidth}
\centering
\includegraphics[width=\linewidth]{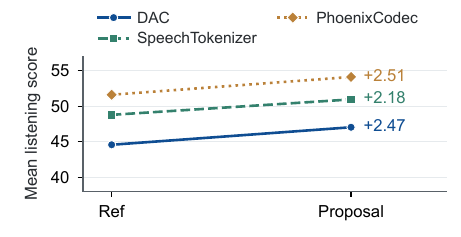}
\caption{Mean listening scores for Ref
and ungated Proposal. Labels show mean differences from Ref.}
\label{fig:subjective_evaluation}
\end{wrapfigure}

We conduct a blinded, randomized MUSHRA-style test at
$\bar d\in\{2,4\}$ with hidden references and low-pass
anchors. The 35 completed non-QA sessions provide 140
ratings per method per codec, with reconstructions
matched in total bits.
The number of unique listeners
could not be verified.
DAC uses LRAC public clean speech; SpeechTokenizer and
PhoenixCodec use LibriSpeech test-clean. Comparisons are
within the codec.

Ungated Proposal scores 2.18--2.51
mean points above Ref (Figure~\ref{fig:subjective_evaluation}),
but all three pointwise 95\% confidence intervals from
a crossed bootstrap over sessions and source utterances
include zero.
All completed non-QA sessions are retained; frequent
low hidden-reference ratings limit this descriptive evidence.
A separate A/B analysis restricted to
stimuli accepted by the frozen selector does not establish
a preference for Proposal.
Full results and diagnostics appear in
Appendix~\ref{app:subjective_evaluation}.

\subsection{Ablations and Analysis}
\label{sec:ablations}

\paragraph{Selection criteria.}
Compared with perceptual-only selection, the conjunction reduces
input-level PESQ drops from 1.6--3.4\% to 0--0.2\%
on test-clean at $\bar d=4$,
at lower acceptance and mean gain
(Table~\ref{tab:app_selectors} in
Appendix~\ref{app:selection_analysis}).
Relative to fidelity-only selection, it adds positive UTMOS gain
but lowers PESQ drops only for PhoenixCodec.
On DAC confirmation at $\bar d=4$,
fidelity-only accepts 558 of 3,072 clips, versus 392 for
Selective, and records 36 versus 25 drop clusters at $m=0.05$.
These are recorded counts; Table~\ref{tab:selective_risk}
reports a conservative count of 28 for Selective. Because
acceptance differs, this comparison does not isolate the
benefit of UTMOS at matched acceptance. Fidelity-only skips
UTMOS scoring (30\,ms median per pair) but still reconstructs
both candidates.

\paragraph{Allocator design.}
On 1,021 reused DAC calibration clusters at $\bar d=4$, removing
smoothing increases the cluster-level PESQ-drop rate from 25.27\%
to 35.95\%, while mean gain changes from 0.0105 to 0.0115 and its
paired difference interval includes zero. The ensemble also does
not outperform its strongest observed member (gain 0.0119; drop rate 23.31\%). Full results appear in Appendix~\ref{app:allocator_ablations}.

\section{Conclusion}
\label{sec:conclusion}

Agreeing on Allocation uses shared first-stage codes to
reallocate fixed RVQ budgets in frozen codecs
by recomputing allocations at the
receiver instead of transmitting frame-wise maps.
Gains vary by codec; Selective improves
mean PESQ over matched random acceptance on test-clean.
Held-out evaluation bounds unconditional cluster-level
PESQ-drop risk under stated assumptions.
Future work targets faster coordination and independent
perceptual validation.

\subsection*{AI Use Statement}

Generative AI tools, including OpenAI ChatGPT and Codex, were used for language polishing, literature discovery and organization, and limited assistance with code editing and debugging. All AI-assisted text and code were reviewed by the authors, and all reported experiments, analyses, and claims were independently verified. Generative AI was not relied upon to establish the statistical guarantees reported in the paper; their formulation, assumptions, derivations, and scope were independently verified by the authors. The authors take full responsibility for the content and results presented in this work.

\subsection*{Ethics Statement}

Our subjective listening study collected 35 completed non-QA sessions through an anonymous public link. All participants received a study description and explicitly provided informed consent before taking part. Participation was voluntary. The listening materials were used in accordance with the applicable licenses and permitted uses.

\subsection*{Reproducibility Statement}

The \href{https://github.com/ShuanglinLi/Agreeing-on-Allocation}{public code repository}
provides the shared-prefix allocator, exact-budget solver, selective deployment
rule, bitstream implementation, and frozen policy configurations. A synthetic
demo tests encoder--decoder agreement without pretrained weights. The DAC
example requires separately supplied allocator, codec, and UTMOS checkpoints.
The \href{https://openreview.net/forum?id=Ox5olvrFJe}{OpenReview supplement}
contains archived scores, analysis scripts, and selected audio examples.
The repository includes a script to recompute the paired differences in
Table~\ref{tab:fixed_budget_reallocation} from the archived scores without
rerunning inference.

\bibliography{iclr2027_conference}
\bibliographystyle{iclr2027_conference}

\clearpage

\appendix
\section{Method Details}
\label{app:method_details}

\subsection{Reference Policies and Allocator Architecture}
\label{app:reference_allocator}
Ref is a frozen codec-specific allocation policy, not necessarily uniform
allocation. DAC, SpeechTokenizer, and PhoenixCodec use frozen reference
cost predictors. Writing their predicted depth cost as $C_{t,d}$, the
cumulative score is $v^{\mathrm{ref}}_{t,d}=-C_{t,d}$ and the marginal
score for each additional stage is
\begin{equation}
u^{\mathrm{ref}}_{t,k}=v^{\mathrm{ref}}_{t,k}-v^{\mathrm{ref}}_{t,k-1},
\qquad k=2,\ldots,K.
\end{equation}
These scores anchor the learned correction.
For each codec, Ref predicts depth costs
from the shared first-stage latent $q^{(1)}$ and the operating
point $\bar d$. A 96-channel temporal convolutional predictor
is shared across rates. A 48-channel rate-conditioned residual
calibrator is fitted with the base predictor frozen.

The teacher costs are multi-resolution
log-magnitude STFT errors against clean targets, computed from
the frozen codec's cumulative reconstructions at each depth.
The base predictor fits depth-centered costs with Smooth L1
loss plus $0.10$ times the cross-entropy loss on exact-budget
teacher paths. The residual stage uses the same cross-entropy
loss plus $0.05$ times the Smooth L1 loss. Each stage runs for
5,000 updates and selects its checkpoint by held-out loss.
From 768 source utterances, each with clean, noisy, and
reverberant views, each stage uses 691 sources for fitting
and 77 for validation, with stage-specific splits.

In the original test-clean evaluation
(Table~\ref{tab:fixed_budget_reallocation}), Ref and Proposal
share a CPU float32 exact-budget DP ($B=T\bar d$, $\lambda=0.1$;
ties favor smaller depths). Ref uses uncorrected utilities;
Proposal averages three corrected tables. A separate DAC
check at $\bar d=4$ recovered the Ref depth sequence on all
1,000 LRAC public-test inputs with zero correction
(Appendix~\ref{app:coordination_results}).

The allocator normalizes the first-stage latent using channel statistics
estimated on fitting data and stored with the checkpoint. A pointwise
convolution maps it to 128 channels. The normalized operating point
$(\bar d-1)/(K-1)$ passes through a two-layer MLP with a SiLU activation,
producing a feature-wise scale and shift. The scale is applied as
$1+0.1\tanh(s)$.
Four residual temporal blocks use dilations $1,2,4,8$. Each block contains
eight-group normalization, SiLU, a kernel-five depthwise convolution,
a pointwise value/gate projection, sigmoid gating, and a pointwise output
projection. Separate pointwise heads predict $K-1$ corrections for each
supported operating point. Head weights and biases are initialized to zero.

Let $a_{t,k}$ be a head output and
$s_u=\max\{\operatorname{std}_{t,k}(u^{\mathrm{ref}}_{t,k}),10^{-4}\}$,
using the population standard deviation over additional-stage marginals.
The bounded correction is
\begin{equation}
\Delta u_{t,k}=0.35s_u\tanh(a_{t,k}).
\end{equation}
Three independently seeded allocators produce utility tables that are
averaged before optimization. They are ensemble members, not independent
repetitions of a three-model experiment. The current proposal does not use
the member-disagreement rejection rule present in earlier development code.

\subsection{Training and Budget-Constrained Optimization}
\label{app:training_optimization}
Training uses a frozen bank of 25 complete candidate allocations per input
condition and operating point, scored by PESQ against clean targets.
The bank provides allocation-level supervision; it does not identify true
frame-wise marginal gains. Candidate paths and their scores remain fixed
during allocator fitting.
The bank contains the reference-controller and first-stage-energy paths,
three constant mixtures (weights 0.25, 0.50, and 0.75), sixteen
single-feature sigmoid mixtures (energy, temporal motion, local roughness,
or stage index, with coefficients $-2,-1,1,2$), and four joint
energy/stage mixtures (coefficients $\pm1$).
Energy and reference marginals are separately RMS-normalized before mixing;
feature standardization is clipped to $[-4,4]$.
Each mixed score table is converted to an exact-budget path.

For candidate $i$, let $s_i$ be its additive predicted score and $Q_i$ its
PESQ score. Within an input, predictions and targets are standardized as
\begin{equation}
z_i=\frac{s_i-\overline s}{\max\{\operatorname{std}(s),10^{-4}\}},
\qquad
\widetilde Q_i=\frac{Q_i-\overline Q}{\max\{\operatorname{std}(Q),0.005\}}.
\end{equation}
The listwise target is $p_i=\operatorname{softmax}(Q/0.02)_i$ and the
prediction is $\widehat p_i=\operatorname{softmax}(z)_i$.
The loss is
\begin{equation}
\mathcal L=-\sum_i p_i\log\widehat p_i
+0.25\operatorname{SmoothL1}(z,\widetilde Q)
+0.02\mathcal L_{\mathrm{dim}}+0.01\mathcal L_{\mathrm{nonneg}}.
\end{equation}
The last two terms penalize positive differences $u_{t,k+1}-u_{t,k}$ and
negative marginals, respectively, using the mean rectified value divided
by $\max\{\operatorname{mean}|u|,10^{-4}\}$. The denominator is detached
from the gradient. These are soft penalties, not hard monotonicity constraints.
The temporal switching penalty is used in allocation, not in the supervised
candidate path score.

For exact-budget inference, define
$V_t(d)=\sum_{k=2}^{d}\bar u_{t,k}$, with $V_t(1)=0$.
Let $F_t(b,d)$ be the best score for the first $t$ frames, total depth $b$,
and current depth $d$. The dynamic program is
\begin{equation}
F_t(b,d)=V_t(d)+\max_{d'\in\{1,\ldots,K\}}
\{F_{t-1}(b-d,d')-\lambda|d-d'|\}.
\end{equation}
Initialize $F_1(d,d)=V_1(d)$ and all infeasible states to $-\infty$.
The final value is $\max_d F_T(B,d)$; traceback recovers the allocation.
The same fixed tie order must be used at both ends. The dense implementation
takes $O(TBK^2)$ time, $O(BK)$ rolling score memory, and $O(TBK)$ traceback
storage. Since $B=T\bar d$, this is not a constant-cost per-frame procedure.
All reported main proposals use $\lambda=0.1$.

\paragraph{Linear-time transitions over depth.}
For a fixed frame $t$ and previous budget $b_0$, write
$f_d=F_{t-1}(b_0,d)$. The left-to-right and right-to-left sweeps
\[
L_d=\max\{f_d,L_{d-1}-\lambda\},
\qquad
R_d=\max\{f_d,R_{d+1}-\lambda\},
\]
with $L_0=R_{K+1}=-\infty$, cover predecessor depths
$d'\le d$ and $d'\ge d$, respectively. Thus
$\max\{L_d,R_d\}=\max_{d'}\{f_{d'}-\lambda|d-d'|\}$.
Adding $V_t(d)$ gives the original DP update at budget
$b=b_0+d$. Computing all $K$ transitions for each $b_0$
takes $O(K)$ rather than $O(K^2)$ time, giving $O(TBK)$
time overall without changing the objective or exact budget.
The reported experiments and timings use the dense solver.

\subsection{Bitstream and Deterministic Coordination}
\label{app:coordination}
The packet header specifies the codec operating configuration, frame count,
and utterance-level mode. All mandatory first-stage indices precede the
later-stage payload. The receiver first reconstructs the canonical first-stage
latent, computes the selected allocation, then parses $d_t-1$ later-stage
indices for each frame. The mode communicates the encoder's selection;
the receiver does not rerun fidelity or UTMOS evaluation.
Shared-prefix allocation removes the frame-wise map, not the header or
byte-alignment overhead. The binary choice has one bit of semantic information
but need not add one separately packed byte or bit to the serialized packet.

Agreement requires identical model parameters, latent reconstruction,
normalization, arithmetic conventions, and solver tie-breaking.
Tests of a particular implementation do not establish universal cross-platform
bit-exactness. Canonical-prefix, recovered-allocation, packet-size, and
reconstruction checks should be interpreted within their recorded numerical
configuration. The recovered DAC comparison disables TF32 consistently across
arms after an earlier canonical-prefix check failed; it does not mix partial
outputs from the earlier numerical configuration.

\section{Selective Deployment and Risk Evaluation}
\label{app:deployment_risk}

\subsection{Selection Criteria and Threshold Selection}
\label{app:selection}
The fidelity criterion compares multi-resolution Mel losses against the
encoder input, not the unavailable clean target. Let $L_{\mathrm{ref}}$
and $L_{\mathrm{prop}}$ be these losses. Its normalized score is
$(L_{\mathrm{ref}}-L_{\mathrm{prop}})/s_{\mathrm{fid}}$, where the positive
scale is frozen per codec and operating point.
The archived development procedure uses the median absolute raw gain with
a $10^{-8}$ floor. The perceptual criterion is the proposal-minus-reference
UTMOS score, and requires a strictly positive difference.

The fidelity-only development threshold is chosen from the grid
$\{0,0.05,0.1,0.2,0.3,0.5,0.75,1,1.5,2\}$.
The archived screening procedure requires acceptance of at least 10\%,
an all-input mean PESQ gain of at least 0.001, and an empirical cluster
event fraction of at most 5\%. Among feasible thresholds it maximizes
acceptance, breaking ties in favor of the smaller threshold;
infeasible settings fall back to Ref. This empirical screening
does not supply a finite-sample risk guarantee. In particular, its development
event-rate target must not be confused with a guaranteed confirmation risk.
The table gives the deployed scales and thresholds read from policy artifacts.
The UTMOS threshold is zero for all settings. Historical result identifiers
ending in ``tau0'' refer to this perceptual threshold, not to zero fidelity
threshold. The perceptual gate is subsequently combined with this frozen fidelity rule;
confirmation outcomes are not used to retune either threshold.

\begingroup\small
\setlength{\tabcolsep}{4pt}
\setlength{\LTcapwidth}{\linewidth}
\begin{longtable}{lrrr}
\caption{Frozen fidelity scales and thresholds; the additional UTMOS threshold is zero.}\label{tab:app_policies}\\
\toprule Codec & $\bar d$ & Scale & $\tau$\\\midrule
\endfirsthead
\toprule Codec & $\bar d$ & Scale & $\tau$\\\midrule
\endhead
DAC & 2 & 0.01673162 & 0.2\\
DAC & 4 & 0.00518614 & 1.0\\
DAC & 6 & 0.00447011 & 0.5\\
SpeechTokenizer & 2 & 0.02207386 & 0.3\\
SpeechTokenizer & 4 & 0.00992680 & 0.05\\
SpeechTokenizer & 6 & 0.00592482 & 0.75\\
PhoenixCodec & 2 & 0.00905198 & 1.0\\
PhoenixCodec & 3 & 0.00993145 & 1.0\\
PhoenixCodec & 4 & 0.00833642 & 1.5\\
PhoenixCodec & 5 & 0.00638825 & 0.2\\
\bottomrule
\end{longtable}
\endgroup

Fidelity-only and perceptual-only controls apply the corresponding criterion
to the same proposal/reference outputs. The conjunction accepts their
intersection. Consequently, adding a criterion cannot increase the
unconditional event count on the same evaluation inputs; a lower event count
alone is not evidence of better ranking at fixed acceptance.

\subsection{Cluster Construction and Risk Estimation}
\label{app:risk}

Each of the 1,024 confirmation clusters
contains three 1.2-s clips: clean, noisy, and reverberant.
Selection is applied separately to each clip. A drop is recorded
when an accepted Proposal scores more than $m$ PESQ below its
same-budget Ref, with both reconstructions scored against the
same clean target. A cluster is counted once if any clip has a
recorded drop. Each setting has 3,063 valid PESQ pairs out of
3,072 clips. Failed pairs have two zero placeholders rather than
measured scores. Acceptance and recorded mean gain use all
3,072 clips, with zero gain assigned to failed pairs and Ref
fallbacks. The valid-pair mean excludes failed pairs but retains
valid Ref fallbacks. Conditional drop rates use only accepted
clips with valid pairs (Table~\ref{tab:app_confirm_conditional}).

For the conservative analysis, we treat
each accepted clip with a failed PESQ pair as a possible drop.
For SpeechTokenizer, we use the rerun on the original split
and count the union of clusters with recorded drops and clusters
with accepted scoring failures. For DAC and PhoenixCodec, we add
the number of accepted scoring failures to the recorded cluster
count. This can overcount if multiple failures occur in the same
cluster or if a failure occurs in a cluster with a recorded drop.
Both counts use all 1,024 clusters as the denominator.
Table~\ref{tab:app_confirmation} reports both counts and their
pointwise one-sided 95\% Clopper--Pearson upper bounds at
$m=0.05$. Table~\ref{tab:selective_risk} uses the conservative
count and bound for Selective.

\begingroup
\small
\setlength{\tabcolsep}{3pt}
\setlength{\LTcapwidth}{\linewidth}
\begin{longtable}{@{}ccrrrrrrr@{}}
\caption{Selective confirmation results at $m=0.05$.
The Failed column counts accepted clips with failed PESQ scoring.
Recorded (Rec.) and conservative (Cons.) drop counts and
pointwise one-sided 95\% Clopper--Pearson upper bounds use all
1,024 clusters per setting. Mean PESQ gain over Ref uses either
all 3,072 clips, with zero gain for failed pairs, or the 3,063
clips with valid pairs. SpeechTokenizer uses the rerun on the
original split.}
\label{tab:app_confirmation}\\
\toprule
\multirow{2}{*}{Codec}
& \multirow{2}{*}{$\bar d$}
& \multicolumn{1}{c}{\multirow{2}{*}{Failed}}
& \multicolumn{2}{c}{Drop clusters}
& \multicolumn{2}{c}{Upper bound (\%)}
& \multicolumn{2}{c}{Mean PESQ gain} \\
\cmidrule(lr){4-5}\cmidrule(lr){6-7}\cmidrule(l){8-9}
& & & Rec. & Cons. & Rec. & Cons. & All & Valid \\
\midrule
\endfirsthead
\toprule
\multirow{2}{*}{Codec}
& \multirow{2}{*}{$\bar d$}
& \multicolumn{1}{c}{\multirow{2}{*}{Failed}}
& \multicolumn{2}{c}{Drop clusters}
& \multicolumn{2}{c}{Upper bound (\%)}
& \multicolumn{2}{c}{Mean PESQ gain} \\
\cmidrule(lr){4-5}\cmidrule(lr){6-7}\cmidrule(l){8-9}
& & & Rec. & Cons. & Rec. & Cons. & All & Valid \\
\midrule
\endhead
\multirow{3}{*}{DAC}
    & 2 & 1 & 38 & 39 & 4.84 & 4.95 & 0.00770 & 0.00773 \\*
    & 4 & 3 & 25 & 28 & 3.39 & 3.73 & 0.00398 & 0.00400 \\*
    & 6 & 3 & 41 & 44 & 5.16 & 5.49 & 0.00447 & 0.00448 \\
\addlinespace
\multirow{3}{*}{SpeechTokenizer}
    & 2 & 3 & 24 & 27 & 3.28 & 3.62 & 0.01009 & 0.01012 \\*
    & 4 & 3 & 29 & 31 & 3.84 & 4.06 & 0.00567 & 0.00569 \\*
    & 6 & 0 & 24 & 24 & 3.28 & 3.28 & 0.00238 & 0.00239 \\
\addlinespace
\multirow{4}{*}{PhoenixCodec}
    & 2 & 1 & 31 & 32 & 4.06 & 4.17 & 0.01633 & 0.01638 \\*
    & 3 & 0 & 32 & 32 & 4.17 & 4.17 & 0.02019 & 0.02024 \\*
    & 4 & 1 & 33 & 34 & 4.29 & 4.40 & 0.01407 & 0.01412 \\*
    & 5 & 1 & 39 & 40 & 4.95 & 5.05 & 0.01412 & 0.01416 \\
\bottomrule
\end{longtable}
\endgroup

Coverage assumes independent identically distributed clusters and a policy
and event definition fixed independently of their evaluation outcomes.
Source exclusion checks do not prove speaker independence or eliminate
unknown overlap with pretrained codecs. The results do not imply simultaneous
coverage across settings, conditional-on-acceptance safety, subjective
preference guarantees, or robustness to a different deployment distribution.

\section{Experimental Setup and Reproducibility}
\label{app:experimental_details}

\subsection{Datasets, Splits, and Overlap Checks}
\label{app:exp_data}
LRAC data construction supplies source speech, noise, and room responses.
The public Track-1 set contains 600 clean, 200 noisy, and 200 reverberant
inputs. The controlled allocator bank uses 640 source identities for fitting
and 128 for checkpoint selection, keeping conditions of the same source
together. These counts describe fitting and model selection, not the
confirmation population.

The risk-evaluation reservation contains calibration and confirmation cohorts
of 1,024 clusters each, with three acoustic conditions per cluster.
The documented construction excludes known allocator/selector inputs and
the Phoenix training manifest, applies content-identity checks, and orders
eligible source contents deterministically before splitting. Such reservation
separates known project inputs but does not prove population-random sampling,
speaker disjointness, or exclusion from external codec pretraining.
SpeechTokenizer uses the reserved cohorts after other codec experiments;
they should not be described as globally unseen throughout the research
project. Previously accessed calibration cohorts remain descriptive when
reused for ablations.

The separate fixed test-clean subset contains 1,000 utterances
and 40 speakers, with 202 utterances shorter than three seconds,
492 between three and six seconds, and 306 between six and ten
seconds. No LibriVox chapter or reader IDs
matched test-clean among the 768 LibriTTS sources shared by
Ref and Proposal or the 512 fidelity-threshold sources per
codec. Ref uses stage-specific splits of those 768 sources;
Proposal uses a 640/128 fit/selection split. In the broader
LRAC train/validation pool, comparable IDs cover 7,987 of
134,802 sources. An acoustic screen of the full pool against
all 2,620 official test-clean utterances found no verified
recording duplicates. Neither check rules out cross-corpus
chapter overlap or codec pretraining exposure; test-clean
remains a descriptive benchmark.

\subsection{Codec Configurations and Training Settings}
\label{app:exp_implementation}
For Proposal, the encoder, decoder, and RVQ codebooks remain frozen. DAC and
SpeechTokenizer use eight RVQ stages and mean depths 2, 4, and 6;
PhoenixCodec uses six stages and mean depths 2, 3, 4, and 5.
SpeechTokenizer runs at 16\,kHz; the other codecs run at 24\,kHz.
SpeechTokenizer outputs are resampled to the common evaluation rate using
the same preprocessing for all compared methods.

The structured allocator recipe uses AdamW with learning rate
$3\times10^{-4}$, weight decay $10^{-4}$, batch size 32, and gradient-norm
clipping at 1.0 for 10,000 updates. Batches sample candidate-bank rows with
replacement. Checkpoints are evaluated every 250 updates, selecting the one
with minimum candidate-bank PESQ regret on the selection partition.
There is no learning-rate schedule in this training loop.
Three models are trained per codec; normalization statistics and supported
rate heads are saved with each model. Reference-controller fitting and structured-allocator fitting are separate stages. The reference cost predictor is fixed before structured-allocator training and is not updated during that stage. The 10,000-update budget reported above applies only to the structured allocator and excludes reference-controller fitting.

\subsection{Baselines and Budget Matching}
\label{app:exp_baselines}
CBR uses a constant RVQ depth at the requested operating point. Ref uses the
codec-specific frozen reference policy. Proposal uses learned shared-prefix
allocation without deployment selection; Selective chooses between Proposal
and Ref. Allocation-quality comparisons match $B=T\bar d$ code indices.
This equality does not by itself equate bitrates across different codecs.

Coordination comparisons instead charge actual serialized bytes, including
the header, RVQ indices, allocation signaling, and padding. Compressed-Map
uses the same utility predictor but sends the depth sequence, reducing the
budget available for indices. The map syntax uses run lengths capped at 16,
four bits for run length minus one, and $\lceil\log_2 K\rceil$ bits for depth.
Explicit-Map stores uncompressed per-frame counts.
The compressed-map allocation implementation uses a Lagrangian sequence
solver with repair/fill rather than the same exact index-budget DP.
Thus the operational comparison includes the charged-map optimization
procedure as well as the signaling cost; it does not isolate a purely
byte-removal intervention on an unchanged allocation.

\subsection{Metrics and Statistical Procedures}
\label{app:exp_selectors}
We report PESQ~\citep{rix2001pesq}, UTMOS~\citep{saeki2022utmos},
ViSQOL~\citep{chinen2020visqol}, STOI~\citep{taal2011stoi},
ESTOI~\citep{jensen2016estoi}, and SI-SDR~\citep{leroux2019sisdr}.
Reference-based scores compare each reconstruction with the clean target;
the selection-time Mel criterion instead uses the actual encoder input.
UTMOS is reference-free. PESQ and UTMOS are aligned with training and
selection, respectively, and should not be treated as independent confirmation
of the perceptual objectives they helped optimize.

Test-clean intervals use paired speaker-bootstrap resampling, with 10,000
replicates and percentile endpoints. Controlled-condition intervals resample
whole source clusters, preserving their paired views and method outputs.
These pointwise intervals do not provide simultaneous inference across all
metrics and operating points. Invalid scoring cases must use the same
exclusion cohort for all compared variants, as in the allocator ablation below.

Random@Acceptance samples the same number of accepted proposals as Selective
without replacement within each codec--operating-point cell and averages
1,000 draws. This is a retrospective matched-usage diagnostic, not a deployable
policy fitted independently of the batch. Variability across random draws
is distinct from sampling uncertainty across utterances or speakers.

\section{Extended Results and Ablations}
\label{app:extended_results}

\subsection{Full Fixed-Budget Results}
\label{app:fixed_budget_results}
Table~\ref{tab:app_proposal_metrics} reports Proposal-minus-Ref contrasts for
all six metrics and all operating points on test-clean. The allocator is
ungated in these comparisons. These entries must not be confused with
Selective-minus-Ref gains in the deployment experiment.

\begingroup\small
\setlength{\tabcolsep}{4pt}
\setlength{\LTcapwidth}{\linewidth}
\begin{longtable}{lrlrr}
\caption{Proposal-minus-Ref contrasts on test-clean, with pointwise 95\% paired speaker-bootstrap intervals.}\label{tab:app_proposal_metrics}\\
\toprule Codec & $\bar d$ & Metric & Gain & 95\% interval\\\midrule
\endfirsthead
\toprule Codec & $\bar d$ & Metric & Gain & 95\% interval\\\midrule
\endhead
DAC & 2 & PESQ & +0.07203 & [+0.06396, +0.08042]\\
DAC & 2 & UTMOS & +0.15893 & [+0.14200, +0.17512]\\
DAC & 2 & VISQOL & +0.05077 & [+0.03616, +0.06453]\\
DAC & 2 & STOI & +0.00859 & [+0.00755, +0.00960]\\
DAC & 2 & ESTOI & +0.01230 & [+0.01078, +0.01373]\\
DAC & 2 & SI-SDR & +0.03370 & [-0.20459, +0.23531]\\
DAC & 4 & PESQ & +0.03396 & [+0.02834, +0.04045]\\
DAC & 4 & UTMOS & +0.05068 & [+0.04482, +0.05663]\\
DAC & 4 & VISQOL & +0.02166 & [+0.01274, +0.03039]\\
DAC & 4 & STOI & +0.00247 & [+0.00214, +0.00280]\\
DAC & 4 & ESTOI & +0.00369 & [+0.00319, +0.00426]\\
DAC & 4 & SI-SDR & -0.02065 & [-0.10176, +0.07152]\\
DAC & 6 & PESQ & +0.05281 & [+0.03937, +0.06677]\\
DAC & 6 & UTMOS & +0.06662 & [+0.05582, +0.07818]\\
DAC & 6 & VISQOL & +0.00760 & [-0.00633, +0.02144]\\
DAC & 6 & STOI & +0.00282 & [+0.00187, +0.00371]\\
DAC & 6 & ESTOI & +0.00462 & [+0.00311, +0.00607]\\
DAC & 6 & SI-SDR & +0.02100 & [-0.13521, +0.20737]\\
SpeechTokenizer & 2 & PESQ & +0.02850 & [+0.02447, +0.03248]\\
SpeechTokenizer & 2 & UTMOS & +0.10620 & [+0.09402, +0.11838]\\
SpeechTokenizer & 2 & VISQOL & +0.03493 & [+0.02627, +0.04428]\\
SpeechTokenizer & 2 & STOI & +0.00747 & [+0.00653, +0.00846]\\
SpeechTokenizer & 2 & ESTOI & +0.01062 & [+0.00924, +0.01193]\\
SpeechTokenizer & 2 & SI-SDR & +0.55164 & [+0.49777, +0.60530]\\
SpeechTokenizer & 4 & PESQ & +0.02345 & [+0.01854, +0.02844]\\
SpeechTokenizer & 4 & UTMOS & +0.03580 & [+0.02863, +0.04225]\\
SpeechTokenizer & 4 & VISQOL & +0.04515 & [+0.03334, +0.05703]\\
SpeechTokenizer & 4 & STOI & +0.00311 & [+0.00275, +0.00348]\\
SpeechTokenizer & 4 & ESTOI & +0.00439 & [+0.00374, +0.00504]\\
SpeechTokenizer & 4 & SI-SDR & +0.24713 & [+0.21815, +0.27880]\\
SpeechTokenizer & 6 & PESQ & +0.00587 & [-0.00084, +0.01266]\\
SpeechTokenizer & 6 & UTMOS & +0.00661 & [+0.00162, +0.01159]\\
SpeechTokenizer & 6 & VISQOL & +0.00367 & [-0.01719, +0.02531]\\
SpeechTokenizer & 6 & STOI & +0.00211 & [+0.00175, +0.00244]\\
SpeechTokenizer & 6 & ESTOI & +0.00284 & [+0.00215, +0.00343]\\
SpeechTokenizer & 6 & SI-SDR & +0.29524 & [+0.25474, +0.32927]\\
PhoenixCodec & 2 & PESQ & +0.04344 & [+0.03667, +0.05002]\\
PhoenixCodec & 2 & UTMOS & +0.04311 & [+0.03298, +0.05444]\\
PhoenixCodec & 2 & VISQOL & +0.01806 & [+0.00890, +0.02753]\\
PhoenixCodec & 2 & STOI & +0.00179 & [+0.00132, +0.00230]\\
PhoenixCodec & 2 & ESTOI & +0.00247 & [+0.00181, +0.00315]\\
PhoenixCodec & 2 & SI-SDR & +0.03531 & [-0.13650, +0.20823]\\
PhoenixCodec & 3 & PESQ & +0.03878 & [+0.03173, +0.04580]\\
PhoenixCodec & 3 & UTMOS & +0.01811 & [+0.00933, +0.02725]\\
PhoenixCodec & 3 & VISQOL & -0.00880 & [-0.01651, -0.00106]\\
PhoenixCodec & 3 & STOI & +0.00097 & [+0.00057, +0.00134]\\
PhoenixCodec & 3 & ESTOI & +0.00131 & [+0.00069, +0.00193]\\
PhoenixCodec & 3 & SI-SDR & -0.03960 & [-0.19463, +0.10858]\\
PhoenixCodec & 4 & PESQ & +0.02065 & [+0.01549, +0.02639]\\
PhoenixCodec & 4 & UTMOS & +0.00597 & [+0.00041, +0.01123]\\
PhoenixCodec & 4 & VISQOL & -0.00738 & [-0.01889, +0.00325]\\
PhoenixCodec & 4 & STOI & -0.00003 & [-0.00039, +0.00029]\\
PhoenixCodec & 4 & ESTOI & +0.00024 & [-0.00030, +0.00072]\\
PhoenixCodec & 4 & SI-SDR & -0.06250 & [-0.14594, +0.02102]\\
PhoenixCodec & 5 & PESQ & +0.00657 & [+0.00380, +0.00943]\\
PhoenixCodec & 5 & UTMOS & -0.00010 & [-0.00251, +0.00224]\\
PhoenixCodec & 5 & VISQOL & -0.00983 & [-0.02114, +0.00091]\\
PhoenixCodec & 5 & STOI & +0.00039 & [+0.00026, +0.00052]\\
PhoenixCodec & 5 & ESTOI & +0.00056 & [+0.00034, +0.00076]\\
PhoenixCodec & 5 & SI-SDR & +0.01643 & [-0.02941, +0.06704]\\
\bottomrule
\end{longtable}
\endgroup

Table~\ref{tab:app_cbr_contrasts}
complements Table~\ref{tab:app_proposal_metrics} by reporting
both contrasts against CBR. For Proposal versus Ref, the
pointwise intervals lie above zero in nine of ten settings
for STOI and nine of ten for ESTOI. ViSQOL does not improve
uniformly: for PhoenixCodec at $\bar d=3$, its interval lies
below zero. These results are on test-clean, not the held-out
confirmation set.

\begin{table}[tb]
\centering
\caption{CBR-referenced gains on
1,000 LibriSpeech test-clean utterances at matched RVQ-index
budgets. Each cell gives the mean paired difference and its
pointwise 95\% paired speaker-bootstrap interval. Proposal
is ungated.}
\label{tab:app_cbr_contrasts}
\begingroup
\small
\setlength{\tabcolsep}{4pt}
\newcommand{\gainci}[3]{\shortstack{$#1$\\{\scriptsize $[#2,#3]$}}}
\begin{tabular*}{\linewidth}{@{\extracolsep{\fill}}lccccc@{}}
\toprule
Codec & $\bar d$ & \multicolumn{2}{c}{Ref $-$ CBR}
                 & \multicolumn{2}{c}{Proposal $-$ CBR} \\
\cmidrule(lr){3-4}\cmidrule(l){5-6}
& & PESQ & ViSQOL & PESQ & ViSQOL \\
\midrule
DAC & 2 & \gainci{.0939}{.0817}{.1065} & \gainci{.0663}{.0518}{.0820} & \gainci{.1659}{.1500}{.1826} & \gainci{.1171}{.0930}{.1416} \\
& 4 & \gainci{.0965}{.0837}{.1096} & \gainci{.0486}{.0334}{.0637} & \gainci{.1304}{.1140}{.1480} & \gainci{.0703}{.0512}{.0889} \\
& 6 & \gainci{.0100}{.0026}{.0198} & \gainci{.0001}{-.0089}{.0089} & \gainci{.0628}{.0434}{.0840} & \gainci{.0077}{-.0118}{.0270} \\
\addlinespace
SpeechTokenizer & 2 & \gainci{.1004}{.0873}{.1140} & \gainci{.1407}{.1184}{.1639} & \gainci{.1289}{.1130}{.1452} & \gainci{.1756}{.1475}{.2045} \\
& 4 & \gainci{.0626}{.0519}{.0738} & \gainci{.1140}{.0926}{.1395} & \gainci{.0860}{.0729}{.0995} & \gainci{.1592}{.1296}{.1919} \\
& 6 & \gainci{.0092}{.0022}{.0163} & \gainci{.0290}{.0153}{.0441} & \gainci{.0151}{.0026}{.0276} & \gainci{.0327}{.0039}{.0635} \\
\addlinespace
PhoenixCodec & 2 & \gainci{.1380}{.1184}{.1570} & \gainci{.3613}{.3078}{.4150} & \gainci{.1814}{.1604}{.2028} & \gainci{.3793}{.3272}{.4314} \\
& 3 & \gainci{.1633}{.1456}{.1817} & \gainci{.3781}{.3319}{.4247} & \gainci{.2021}{.1839}{.2214} & \gainci{.3693}{.3255}{.4117} \\
& 4 & \gainci{.1016}{.0858}{.1160} & \gainci{.1497}{.1128}{.1857} & \gainci{.1223}{.1063}{.1377} & \gainci{.1423}{.1070}{.1784} \\
& 5 & \gainci{.0387}{.0309}{.0473} & \gainci{.0707}{.0517}{.0878} & \gainci{.0453}{.0378}{.0535} & \gainci{.0609}{.0407}{.0804} \\
\bottomrule
\end{tabular*}
\endgroup
\end{table}

\begin{table}[tb]
\centering
\caption{Ungated Proposal minus Ref in
PESQ on reserved 1.2-s confirmation clips. Each setting has
1,021 valid clean pairs and 3,063 valid pairs across clean,
noisy, and reverberant conditions. Intervals are pointwise
paired 95\% bootstrap intervals over source clusters.
DAC and PhoenixCodec use archived scores; SpeechTokenizer
uses a rerun on the same reserved split.}
\label{tab:app_heldout_allocation}
\begingroup
\small
\begin{tabular*}{\linewidth}{@{\extracolsep{\fill}}lccc@{}}
\toprule
Codec & $\bar d$ & Clean & All conditions \\
\midrule
DAC & 2 & $0.0243\ [0.0175,0.0311]$ & $0.0200\ [0.0156,0.0244]$ \\
    & 4 & $0.0144\ [0.0075,0.0213]$ & $0.0070\ [0.0030,0.0111]$ \\
    & 6 & $0.0118\ [0.0022,0.0209]$ & $0.0096\ [0.0050,0.0142]$ \\
\addlinespace
SpeechTokenizer
    & 2 & $0.0191\ [0.0139,0.0245]$ & $0.0156\ [0.0122,0.0190]$ \\
    & 4 & $0.0046\ [-0.0007,0.0099]$ & $0.0064\ [0.0033,0.0095]$ \\
    & 6 & $-0.0021\ [-0.0084,0.0044]$ & $0.0016\ [-0.0022,0.0055]$ \\
\addlinespace
PhoenixCodec
    & 2 & $0.0496\ [0.0394,0.0598]$ & $0.0397\ [0.0334,0.0461]$ \\
    & 3 & $0.0663\ [0.0540,0.0782]$ & $0.0526\ [0.0446,0.0605]$ \\
    & 4 & $0.0563\ [0.0452,0.0677]$ & $0.0449\ [0.0374,0.0528]$ \\
    & 5 & $0.0430\ [0.0346,0.0516]$ & $0.0325\ [0.0272,0.0379]$ \\
\bottomrule
\end{tabular*}
\endgroup
\end{table}

\subsection{Rate--Distortion Curves}
\label{app:rate_distortion}
\begin{figure}[tbp]
\centering
\includegraphics[width=\linewidth]{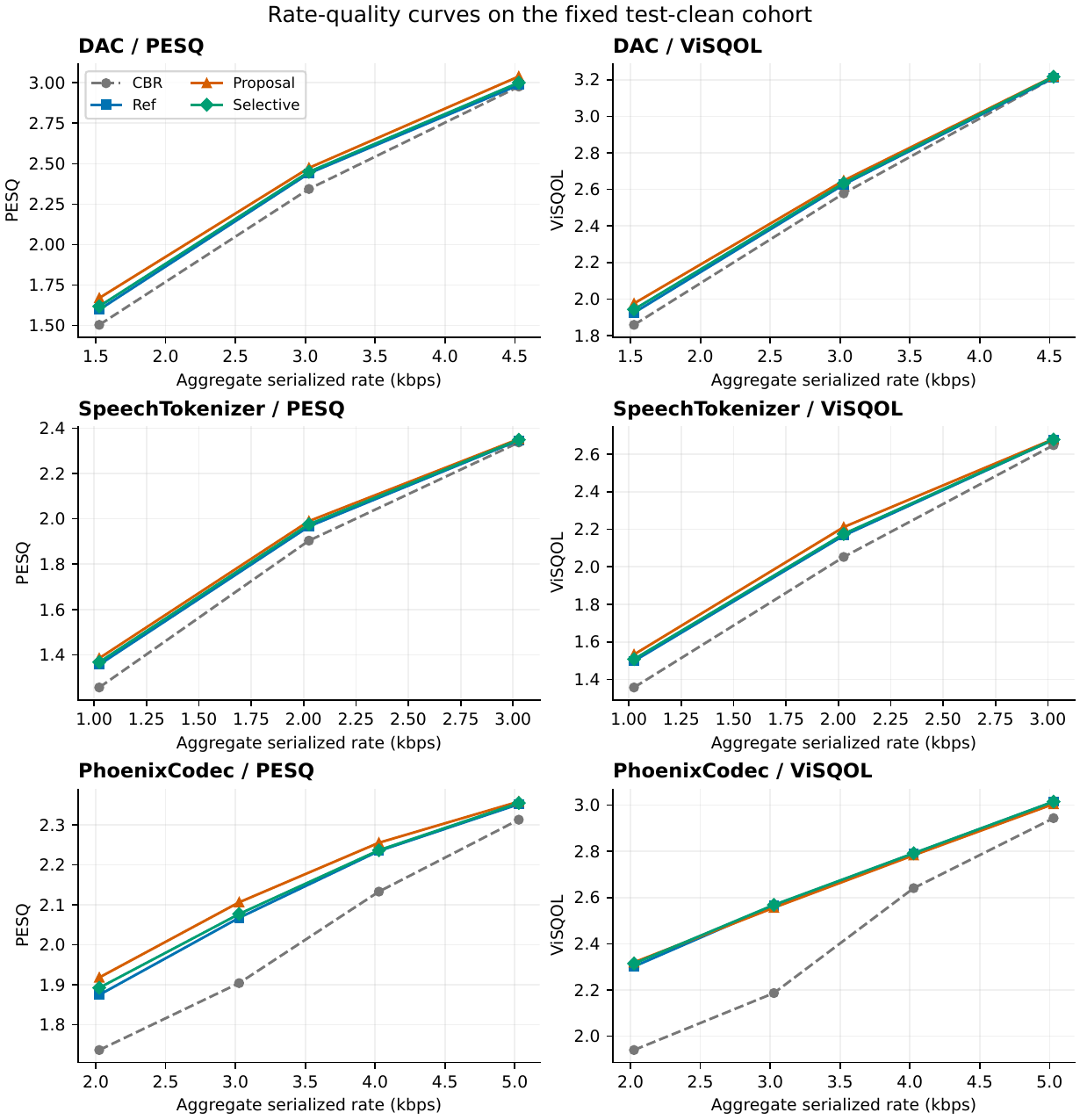}
\caption{Rate--distortion curves on the fixed 1,000-utterance test-clean
cohort. Rows show DAC, SpeechTokenizer, and PhoenixCodec; columns show
PESQ and ViSQOL (higher is better). The horizontal axis reports total
serialized rate, including the header and byte-alignment padding.
CBR, Ref, Proposal, and Selective use matched per-utterance byte budgets
within each codec and operating point. Lines connect evaluated operating
points; intermediate bitrates were not evaluated.}
\label{fig:app_rate_distortion}
\end{figure}

Figure~\ref{fig:app_rate_distortion} complements the fixed-budget contrasts
with absolute PESQ and ViSQOL scores across measured rates on the same
1,000-utterance LibriSpeech test-clean cohort. We evaluate CBR, Ref,
Proposal, and Selective at $\bar d\in\{2,4,6\}$ for DAC and SpeechTokenizer,
and $\bar d\in\{2,3,4,5\}$ for PhoenixCodec. Selective uses the frozen
deployment policy described in Appendix~\ref{app:selection}.

For each codec, operating point, and method, the total serialized rate is
\begin{equation}
R_{\mathrm{total}} =
\frac{8\sum_{i=1}^{N} S_i}{1000\sum_{i=1}^{N} L_i}
\quad\text{kbps},
\label{eq:app_serialized_rate}
\end{equation}
where $S_i$ is the complete serialized packet size in bytes and $L_i$ is
the input duration in seconds. This accounting includes the 14-byte
header, RVQ payload, and terminal byte-alignment padding. Rate is computed
from aggregate bytes and duration, whereas quality scores are averaged
over utterances. Within each codec and operating point, all four methods
have identical per-utterance serialized packet sizes. Codec-specific
frame rates and codebook configurations mean that the same $\bar d$ need
not yield the same bitrate across codecs.

\subsection{Coordination Quality and Timing Results}
\label{app:coordination_results}
Table~\ref{tab:app_coordination} reports 1,000 LRAC public-test inputs
at $\bar d=4$ and matched total transmitted bytes. Time is median receiver
coordination time, excluding waveform decoding, not end-to-end latency.
Shared-Prefix has higher mean ViSQOL than Compressed-Map for all three
codecs; both remain below Ref on PhoenixCodec. The comparison includes
solver differences as well as signaling overhead.

\begin{table}[htbp]
\centering\small
\caption{Complete coordination results. Gains are ViSQOL relative to Ref;
map size is mean bytes per input and time is median milliseconds.}
\label{tab:app_coordination}
\begin{tabular}{llrrr}
\toprule Codec & Method & Gain & Map (B) & Time (ms)\\\midrule
DAC & Shared-Prefix & 0.019 & 0.0 & 508.88\\
DAC & Compressed-Map & 0.007 & 35.2 & 0.67\\
SpeechTokenizer & Shared-Prefix & 0.028 & 0.0 & 316.54\\
SpeechTokenizer & Compressed-Map & 0.014 & 24.6 & 0.43\\
PhoenixCodec & Shared-Prefix & -0.003 & 0.0 & 462.50\\
PhoenixCodec & Compressed-Map & -0.010 & 33.0 & 0.76\\
\bottomrule\end{tabular}
\end{table}

\paragraph{Same-solver coordination control.}
On 1,000 LRAC public-test inputs at the DAC $\bar d=4$
operating point, both arms use the same utility predictor,
switching penalty, and sender-side exact-budget DP.
We first measure the RLE map for the original-budget Proposal
schedule: 36.80 bytes per input on average. The map arm starts
by reserving that per-input map cost, rounded up to a whole
index, and reruns the DP at the reduced index budget. If the
new map and index payload still exceed the body budget, we
reduce the index budget by enough whole indices to cover the
excess and rerun the DP. The final map averages 36.88 bytes;
the remaining body budget is padding (median 8 bits).
Both packets include a 14-byte header and match in serialized
size for every input. The DP is exact at each tested index
budget, but this procedure does not jointly optimize the map
and index allocation.

\begin{table}[tb]
\centering
\small
\caption{Map-free Proposal minus RLE-map
at equal serialized bytes on frozen DAC. Intervals are pointwise
paired 95\% bootstrap intervals over 949 reference-file-hash
clusters.}
\label{tab:app_dac_same_solver}
\begin{tabular}{lcc}
\toprule
Metric & Mean difference & 95\% CI \\
\midrule
PESQ   & $+0.0141$ & $[0.0125,0.0156]$ \\
ViSQOL & $+0.0114$ & $[0.0086,0.0141]$ \\
\bottomrule
\end{tabular}
\end{table}

\paragraph{Zero-correction check.}
In a separate check on the same inputs, setting the learned
correction to zero and retaining the Proposal solver recovered
the Ref depth sequence on all 1,000 inputs. This checks
allocation agreement at this DAC operating point, not
bitwise equivalence of the utility tables.

\subsection{Selector Controls and Threshold Sweeps}
\label{app:selection_analysis}
Table~\ref{tab:app_selectors} extends the main selector ablation to all
operating points. The event rate here is input-level on the descriptive
test-clean set, not the three-condition cluster-level confirmation risk.
No threshold is selected from these reported test-clean outcomes.

\begingroup\small
\setlength{\tabcolsep}{4pt}
\setlength{\LTcapwidth}{\linewidth}
\begin{longtable}{lrlrrr}
\caption{Test-clean selector controls. Gain averages over all inputs; Drop is input-level.}\label{tab:app_selectors}\\
\toprule Codec & $\bar d$ & Selector & Accept (\%) & PESQ gain & Drop (\%)\\\midrule
\endfirsthead
\toprule Codec & $\bar d$ & Selector & Accept (\%) & PESQ gain & Drop (\%)\\\midrule
\endhead
DAC & 2 & Proposal & 100.0 & +0.07203 & 2.20\\
DAC & 2 & Fidelity & 20.8 & +0.02176 & 0.10\\
DAC & 2 & Perceptual & 91.6 & +0.06855 & 1.60\\
DAC & 2 & Selective & 19.6 & +0.02097 & 0.10\\
DAC & 4 & Proposal & 100.0 & +0.03396 & 2.30\\
DAC & 4 & Fidelity & 17.4 & +0.01138 & 0.20\\
DAC & 4 & Perceptual & 81.0 & +0.02895 & 1.60\\
DAC & 4 & Selective & 14.9 & +0.00961 & 0.20\\
DAC & 6 & Proposal & 100.0 & +0.05281 & 8.60\\
DAC & 6 & Fidelity & 16.2 & +0.01539 & 0.40\\
DAC & 6 & Perceptual & 83.9 & +0.04942 & 6.30\\
DAC & 6 & Selective & 14.7 & +0.01432 & 0.40\\
SpeechTokenizer & 2 & Proposal & 100.0 & +0.02850 & 1.90\\
SpeechTokenizer & 2 & Fidelity & 28.0 & +0.01239 & 0.30\\
SpeechTokenizer & 2 & Perceptual & 79.9 & +0.02490 & 1.20\\
SpeechTokenizer & 2 & Selective & 23.7 & +0.01121 & 0.10\\
SpeechTokenizer & 4 & Proposal & 100.0 & +0.02345 & 3.10\\
SpeechTokenizer & 4 & Fidelity & 29.4 & +0.01216 & 0.20\\
SpeechTokenizer & 4 & Perceptual & 65.1 & +0.02040 & 1.70\\
SpeechTokenizer & 4 & Selective & 21.1 & +0.00948 & 0.20\\
SpeechTokenizer & 6 & Proposal & 100.0 & +0.00587 & 11.00\\
SpeechTokenizer & 6 & Fidelity & 9.7 & +0.00366 & 0.00\\
SpeechTokenizer & 6 & Perceptual & 50.4 & +0.00585 & 4.90\\
SpeechTokenizer & 6 & Selective & 5.5 & +0.00247 & 0.00\\
PhoenixCodec & 2 & Proposal & 100.0 & +0.04344 & 7.60\\
PhoenixCodec & 2 & Fidelity & 22.6 & +0.02019 & 0.90\\
PhoenixCodec & 2 & Perceptual & 64.1 & +0.03853 & 2.60\\
PhoenixCodec & 2 & Selective & 17.3 & +0.01765 & 0.70\\
PhoenixCodec & 3 & Proposal & 100.0 & +0.03878 & 10.30\\
PhoenixCodec & 3 & Fidelity & 11.9 & +0.01228 & 0.80\\
PhoenixCodec & 3 & Perceptual & 54.2 & +0.03200 & 3.50\\
PhoenixCodec & 3 & Selective & 8.3 & +0.00960 & 0.40\\
PhoenixCodec & 4 & Proposal & 100.0 & +0.02065 & 8.20\\
PhoenixCodec & 4 & Fidelity & 3.6 & +0.00263 & 0.30\\
PhoenixCodec & 4 & Perceptual & 52.7 & +0.01465 & 3.40\\
PhoenixCodec & 4 & Selective & 2.3 & +0.00193 & 0.00\\
PhoenixCodec & 5 & Proposal & 100.0 & +0.00657 & 3.90\\
PhoenixCodec & 5 & Fidelity & 26.3 & +0.00415 & 0.00\\
PhoenixCodec & 5 & Perceptual & 51.1 & +0.00470 & 1.60\\
PhoenixCodec & 5 & Selective & 14.5 & +0.00301 & 0.00\\
\bottomrule
\end{longtable}
\endgroup

\begingroup\small
\setlength{\tabcolsep}{4pt}
\setlength{\LTcapwidth}{\linewidth}
\begin{longtable}{lrrrrrr}
\caption{Matched-acceptance controls. S/R denote Selective/Random; random values average 1,000 draws.}\label{tab:app_matched}\\
\toprule Codec & $\bar d$ & Count & S gain & R gain & S drop (\%) & R drop (\%)\\\midrule
\endfirsthead
\toprule Codec & $\bar d$ & Count & S gain & R gain & S drop (\%) & R drop (\%)\\\midrule
\endhead
DAC & 2 & 196 & +0.02097 & +0.01412 & 0.10 & 0.43\\
DAC & 4 & 149 & +0.00961 & +0.00504 & 0.20 & 0.34\\
DAC & 6 & 147 & +0.01432 & +0.00776 & 0.40 & 1.25\\
SpeechTokenizer & 2 & 237 & +0.01121 & +0.00676 & 0.10 & 0.45\\
SpeechTokenizer & 4 & 211 & +0.00948 & +0.00493 & 0.20 & 0.66\\
SpeechTokenizer & 6 & 55 & +0.00247 & +0.00032 & 0.00 & 0.60\\
PhoenixCodec & 2 & 173 & +0.01765 & +0.00755 & 0.70 & 1.31\\
PhoenixCodec & 3 & 83 & +0.00960 & +0.00323 & 0.40 & 0.85\\
PhoenixCodec & 4 & 23 & +0.00193 & +0.00048 & 0.00 & 0.19\\
PhoenixCodec & 5 & 145 & +0.00301 & +0.00095 & 0.00 & 0.56\\
\bottomrule
\end{longtable}
\endgroup

Calibration curves sweep the normalized fidelity threshold while fixing
positive UTMOS gain. Their accepted sets are nested. The frozen operating
points are read from the deployment policies, not selected to optimize the
plotted curves. Table~\ref{tab:app_calibration} records the marked points
at the lowest common operating point, $\bar d=2$.

\begingroup\small
\setlength{\tabcolsep}{4pt}
\setlength{\LTcapwidth}{\linewidth}
\begin{longtable}{lrrrrr}
\caption{Frozen calibration points at $\bar d=2$ (1,024 clusters, 3,072 inputs per codec).}\label{tab:app_calibration}\\
\toprule Codec & $\tau$ & Accepted & Events & Accept (\%) & Drop (\%)\\\midrule
\endfirsthead
\toprule Codec & $\tau$ & Accepted & Events & Accept (\%) & Drop (\%)\\\midrule
\endhead
DAC & 0.2 & 447 & 35 & 14.55 & 3.42\\
SpeechTokenizer & 0.3 & 548 & 17 & 17.84 & 1.66\\
PhoenixCodec & 1.0 & 389 & 31 & 12.66 & 3.03\\
\bottomrule
\end{longtable}
\endgroup

\begin{table}[hbp]
\centering
\small
\caption{Recorded PESQ drops under the
frozen Selective policy on the confirmation clips. Valid/accepted
gives the number of accepted clips with valid PESQ pairs over all
accepted clips. Input drop percentages use valid accepted clips
as the denominator; recorded cluster counts are out of 1,024 per
setting. DAC and PhoenixCodec use archived scores; SpeechTokenizer
uses the same rerun as Table~\ref{tab:selective_risk}. The policy is
unchanged across margins. Appendix~\ref{app:risk} explains how
scoring failures enter the conservative counts.}
\label{tab:app_confirm_conditional}
\begingroup
\setlength{\tabcolsep}{3pt}
\begin{tabular*}{\linewidth}{@{\extracolsep{\fill}}lcccccc@{}}
\toprule
Codec & $\bar d$ & Valid/accepted
& \multicolumn{2}{c}{$m=0.05$}
& \multicolumn{2}{c}{$m=0.10$} \\
\cmidrule(lr){4-5}\cmidrule(l){6-7}
& & & Input drops (\%) & Clusters & Input drops (\%) & Clusters \\
\midrule
DAC & 2 & 447/448 & 42 (9.40) & 38 & 14 (3.13) & 14 \\
    & 4 & 389/392 & 28 (7.20) & 25 & 15 (3.86) & 12 \\
    & 6 & 465/468 & 42 (9.03) & 41 & 21 (4.52) & 21 \\
\addlinespace
SpeechTokenizer
    & 2 & 544/547 & 28 (5.15) & 24 &  7 (1.29) &  7 \\
    & 4 & 439/442 & 30 (6.83) & 29 & 11 (2.51) & 11 \\
    & 6 & 301/301 & 26 (8.64) & 24 &  9 (2.99) &  8 \\
\addlinespace
PhoenixCodec
    & 2 & 405/406 & 33 (8.15) & 31 & 16 (3.95) & 15 \\
    & 3 & 412/412 & 35 (8.50) & 32 & 23 (5.58) & 21 \\
    & 4 & 300/301 & 33 (11.00) & 33 & 16 (5.33) & 16 \\
    & 5 & 670/671 & 42 (6.27) & 39 & 13 (1.94) & 13 \\
\bottomrule
\end{tabular*}
\endgroup
\end{table}

For SpeechTokenizer, all confirmation
results reported here use the rerun on the original split with
the frozen gate. At depths 2, 4, and 6, accepted counts were
547, 442, and 301, versus 542, 437, and 282 in the historical
run. Recorded drop-cluster counts at $m=0.05$ were 24, 29,
and 24, versus 24, 30, and 21 historically. The original
per-clip decisions and scores are unavailable, so we cannot
determine why the acceptance counts changed. The historical
counts are not used to compute the reported bounds or
conditional rates.

\subsection{Allocator Ablations}
\label{app:allocator_ablations}
We hold the learned checkpoints and index budget fixed at $\bar d=4$,
disable selection, and vary ensemble membership or the solver's smoothness
penalty. Removing smoothing requires no retraining. The common cohort has
1,021 clusters: three of 1,024 clean targets could not be scored against
themselves by PESQ, so all their conditions are excluded for every variant.
These are descriptive calibration-data ablations, not confirmation estimates.

\begin{table}[htbp]
\centering\small
\caption{DAC allocator ablations on the common calibration cohort.
Gain is mean PESQ relative to Ref; Drop is the cluster percentage
with a PESQ decrease exceeding 0.05.}
\label{tab:app_allocator_ablations}
\begin{tabular}{lrr}
\toprule Allocator & Gain & Drop (\%)\\\midrule
Single model 1 & 0.0119 & 23.31\\
Single model 2 & 0.0085 & 27.03\\
Single model 3 & 0.0097 & 26.35\\
Ensemble & 0.0105 & 25.27\\
Ensemble, no smoothing & 0.0115 & 35.95\\
\bottomrule\end{tabular}
\end{table}

The paired no-smoothing-minus-ensemble PESQ interval includes zero.
The ensemble does not outperform member 1.
The reduction in observed drop frequency should not be interpreted as a
significance claim about drop rates based on a PESQ-mean interval.

\subsection{External Baselines and Adaptation Protocols}
\label{app:external_baselines}

\paragraph{BAMU reproduction.}
The DAC comparison uses 640 fitting and 128 development source
segments, three seeds (20260921--20260923), and 40 training epochs.
It does not reproduce BAMU's original 100-hour training recipe.
The predictor uses convolution widths 128/128/64, kernel sizes
5/3/3, eight-group normalization, GELU, and eight marginal outputs.
These normalization choices are local implementation decisions.
Labels derive from native latent residual reduction rather than
the PESQ-supervised targets of the shared-prefix allocator.
Allocation uses four-frame blocks, 64 multiplier candidates,
batched Viterbi and byte-checked greedy refinement.
The input-scaled multiplier grid is a disclosed local choice.

All methods are evaluated on the same 600 clean, 200 noisy,
and 200 reverberant public LRAC inputs. The research container
uses a 24-byte header; explicit maps use three-bit depths and
Elias-gamma run lengths, with map and code alignment charged
separately. Map bytes reduce the available code payload.
Unused byte slack and transport padding are distinct from
useful payload. This research syntax is not asserted to be an
official BAMU bitstream implementation.
The DAC evaluation disables quantizer TF32 consistently after
a native/canonical-prefix discrepancy was detected; the failed
partial run is not merged with the corrected run.
Raw allocation results do not measure selector performance.
Receiver allocation computation remains necessary for the
map-free arm; quality gains are not claims of latency superiority.

\paragraph{Selective at matched bytes.}
We refit the three BAMU predictors using
the original matched-data recipe and evaluate on the same 1,000
LRAC public-test inputs with frozen DAC at $\bar d=4$. All arms
match serialized bytes per input, including headers, maps, and
padding. The frozen selector chooses between Proposal and Ref
and accepts 76 of 1,000 inputs. BAMU and CBR are not gated.

\begin{table}[tb]
\centering
\small
\caption{Selective minus each baseline
at matched serialized bytes. The BAMU mean averages the three
runs' scores, not their predictions. Intervals are pointwise
95\% paired bootstrap intervals over 949 reference-file-hash
clusters.}
\label{tab:app_selective_bamu}
\begingroup
\begin{tabular*}{\linewidth}{@{\extracolsep{\fill}}lcc@{}}
\toprule
Baseline & $\Delta$PESQ [95\% CI] & $\Delta$ViSQOL [95\% CI] \\
\midrule
BAMU (seed 20260921) & $0.0607\ [0.0532,0.0685]$ & $0.0122\ [0.0027,0.0218]$ \\
BAMU (seed 20260922) & $0.0641\ [0.0570,0.0717]$ & $0.0145\ [0.0052,0.0238]$ \\
BAMU (seed 20260923) & $0.0549\ [0.0481,0.0618]$ & $0.0071\ [-0.0024,0.0164]$ \\
BAMU (three-run mean) & $0.0599\ [0.0535,0.0667]$ & $0.0113\ [0.0028,0.0199]$ \\
CBR & $0.0829\ [0.0765,0.0896]$ & $0.0404\ [0.0323,0.0484]$ \\
Ref & $0.0061\ [0.0044,0.0079]$ & $0.0030\ [0.0015,0.0046]$ \\
\bottomrule
\end{tabular*}
\endgroup
\end{table}

\paragraph{SP-Count.}
SP-Count is a Gogo-inspired shared-coarse count predictor with
our frozen codec, candidate supervision, and evaluation pipeline,
not a reproduction of the full Gogo model. Both raw proposals
and common-gate reconstructions are scored on the public LRAC
set. Its paired bootstrap groups 1,000 inputs into 949
clean-reference-hash clusters, not the three-condition clusters
used for confirmation risk. At DAC depths 4 and 6, gated
Proposal-minus-SP-Count PESQ differences are 0.00440
$[0.00306,0.00581]$ and 0.01238 $[0.00916,0.01606]$.
At depth 2 the difference is $-0.00091$
$[-0.00238,0.00060]$. These intervals are descriptive and
pointwise; no population risk certificate is inferred.
The independent comparison runs use their own recorded numerical
settings and should not be merged row-wise with the BAMU table.

\paragraph{VRVQ adaptation and matched backbone.}
The archived experiment uses SonyResearch/VRVQ source commit
\texttt{1033370e09b108a41b11fde31a959489dfe2d132}.
Paired CBR and VRVQ endpoints are trained on 133,800 LRAC
speech-training items for 300,000 updates at 24 kHz, batch size
eight, and seed 20260823. Both use eight RVQ stages with 1,024
entries, encoder strides $[2,4,4,10]$, and reversed decoder
strides. This is an LRAC adaptation, not the original paper's
44.1-kHz training/evaluation setting.

The post-hoc controller freezes the CBR encoder, codebooks,
and decoder. It learns rate-conditioned shared-prefix scores
from low/mid/high multiscale spectral-distortion targets on
768 training-source utterances and their acoustic views.
Base and residual stages use AdamW with learning rate
$3\times10^{-4}$, batch size 32, and 5,000 updates each;
checkpoint selection uses the training-cache holdout only.
Its 381,472 parameters and supervision differ from the main
structured ensemble. It is reported as a separate shared-prefix
variant, not relabeled as the exact main Proposal.

CBR and post-hoc use identical file bytes, with a 24-byte
header and ten bits per RVQ index. VRVQ's explicit three-bit
depth map adds 225 bits/s and is included in measured rate.
Contrasts interpolate VRVQ quality piecewise linearly at each
input's matched actual bitrate; they are not fresh decodes
at every interpolated point. Evaluation uses all 1,000 public
LRAC inputs with 10,000 paired bootstrap draws. Public outcomes
do not select checkpoints.
VRVQ-minus-CBR PESQ differences are $-0.1871$, $-0.0733$,
and $-0.0040$ at the three matched rates. Its weak lower-rate
performance must be considered when interpreting post-hoc
advantages; these results do not establish general superiority
over end-to-end variable-rate training.

\paragraph{FlexiCodec system-level context.}
FlexiCodec~\citep{li2026flexicodec} is evaluated at native
16 kHz with a common 24-kHz scoring wrapper. Its separate
public LRAC operating points charge codes, durations, and
a 14-byte research transport header. The transport wrapper
is not asserted to be the official wire format.
Table~\ref{tab:external_flexi} reports all 18 public-set points,
not a quality-selected subset. This is system-level context,
not a matched-backbone allocator ablation or a direct claim
that our method dominates FlexiCodec. Same-quantizer changes
in merging alter both rate and quality.

\begin{table}[tb]
\centering\small
\caption{All archived FlexiCodec public-LRAC operating points.
Rate includes the research transport header; scores are absolute means.}
\label{tab:external_flexi}
\begin{tabular}{lrrr}
\toprule
Setting & Total kbps & PESQ & ViSQOL\\\midrule
flexi\_t086\_q01 & 0.1215 & 1.0947 & 1.1993 \\
flexi\_t086\_q04 & 0.3271 & 1.4650 & 1.9664 \\
flexi\_t086\_q08 & 0.6017 & 1.8617 & 2.4343 \\
flexi\_t086\_q12 & 0.8755 & 2.0675 & 2.6753 \\
flexi\_t086\_q16 & 1.1501 & 2.1865 & 2.8095 \\
flexi\_t086\_q24 & 1.6976 & 2.2648 & 2.8880 \\
flexi\_t091\_q01 & 0.1592 & 1.1020 & 1.2073 \\
flexi\_t091\_q04 & 0.4453 & 1.6472 & 2.1611 \\
flexi\_t091\_q08 & 0.8271 & 2.0768 & 2.6849 \\
flexi\_t091\_q12 & 1.2089 & 2.2604 & 2.8845 \\
flexi\_t091\_q16 & 1.5896 & 2.3477 & 2.9743 \\
flexi\_t091\_q24 & 2.3539 & 2.4026 & 3.0197 \\
flexi\_t100\_q01 & 0.2091 & 1.1055 & 1.2272 \\
flexi\_t100\_q04 & 0.6634 & 1.8901 & 2.4063 \\
flexi\_t100\_q08 & 1.2694 & 2.3348 & 2.9643 \\
flexi\_t100\_q12 & 1.8753 & 2.4648 & 3.0972 \\
flexi\_t100\_q16 & 2.4813 & 2.5020 & 3.1331 \\
flexi\_t100\_q24 & 3.6932 & 2.5207 & 3.1484 \\
\bottomrule\end{tabular}
\end{table}

\begin{table}[tb]
\centering\small
\caption{DAC allocation comparisons on 1,000 public LRAC inputs.
(a) Absolute scores at $\bar d=4$ under the BAMU-style
matched-total-byte protocol, without selection.
(b) PESQ gains over Ref under a separate SP-Count protocol;
raw proposals and common-gate outputs are reported separately.
SP-Count is Gogo-inspired, not an official reproduction.}
\label{tab:external_dac}
\setlength{\tabcolsep}{6pt}
\begin{tabular}{lrrr}
\toprule
\multicolumn{4}{l}{(a) Matched-data BAMU-style comparison}\\
Method & PESQ & ViSQOL & Map (B)\\
\midrule
CBR & 2.0318 & 2.6144 & 0.0\\
Ref & 2.1093 & 2.6501 & 0.0\\
BAMU-style, seed 1 & 2.0541 & 2.6421 & 79.5\\
BAMU-style, seed 2 & 2.0462 & 2.6410 & 80.5\\
BAMU-style, seed 3 & 2.0592 & 2.6463 & 80.0\\
Shared-Prefix & 2.1379 & 2.6690 & 0.0\\
\bottomrule
\end{tabular}

\smallskip
\begin{tabular}{crrrr}
\toprule
\multicolumn{5}{l}{(b) SP-Count comparison}\\
& \multicolumn{2}{c}{Raw} & \multicolumn{2}{c}{Common gate}\\
\cmidrule(lr){2-3}\cmidrule(lr){4-5}
$\bar d$ & Proposal & SP-Count & Proposal & SP-Count\\
\midrule
2 & 0.03456 & 0.01666 & 0.00391 & 0.00483\\
4 & 0.02839 & -0.00216 & 0.00548 & 0.00108\\
6 & 0.04747 & -0.00510 & 0.01128 & -0.00110\\
\bottomrule
\end{tabular}
\end{table}

\begin{table}[tb]
\centering\small
\caption{Matched-backbone LRAC comparison. PESQ differences
favor the post-hoc controller. Rates include container costs;
VRVQ is interpolated within its measured per-input rate range.
Intervals are pointwise paired 95\% bootstrap intervals.}
\label{tab:external_vrvq}
\setlength{\tabcolsep}{5pt}
\begin{tabular}{rrrr}
\toprule
Rate (kbps) & Post-hoc $-$ CBR & Post-hoc $-$ VRVQ & 95\% interval\\
\midrule
1.5405 & 0.0558 & 0.2429 & [0.2291, 0.2571]\\
3.0417 & 0.0015 & 0.0748 & [0.0650, 0.0846]\\
4.5437 & -0.0057 & -0.0016 & [-0.0094, 0.0057]\\
\bottomrule
\end{tabular}
\end{table}

\paragraph{DAC entropy-coding protocol.}
Ungated Proposal uses fixed-width RVQ
index packing without entropy coding. Uniform-depth CBR uses
arithmetic coding with a per-stage causal bigram fitted on 4,608
views of 1,536 training utterances. Each stage starts with a
beginning-of-utterance symbol. For each context, we add 64
pseudocounts distributed according to the add-one-smoothed stage
marginal. We divide total serialized bits, including headers,
by total audio duration and linearly interpolate CBR scores
between the measured rates bracketing each Proposal rate,
without extrapolation. Both steps are repeated in each paired
reference-hash bootstrap replicate.
At CBR depth 2, the bigram reduces the measured rate from
1.521 to 1.426\,kbps (6.3\%); at depths 4--8 it increases the
rate relative to fixed-width packing. The higher-rate results
therefore characterize this bigram baseline, not stronger
entropy models such as EnCodec's language model.

\begin{table}[tb]
\centering
\caption{Entropy coding on frozen DAC.
On 1,000 LRAC public-test inputs, we compare ungated Proposal
with uniform-depth CBR using arithmetic coding and a causal
bigram fitted to DAC training indices. We linearly interpolate
CBR scores between the two measured rates bracketing each
Proposal rate, without extrapolation. Rates use actual
serialized bytes, including packet headers, aggregated over
the test set. Differences are Proposal minus interpolated
CBR; intervals are pointwise paired 95\% bootstrap intervals,
clustered by reference-file hash.}
\label{tab:dac_entropy}
\begingroup
\small
\setlength{\tabcolsep}{4pt}
\begin{tabular*}{\linewidth}{@{\extracolsep{\fill}}cccc@{}}
\toprule
Proposal (kbps) & CBR bracket (kbps) &
$\Delta$PESQ [95\% CI] & $\Delta$ViSQOL [95\% CI] \\
\midrule
1.521 & [1.426, 2.257] & +0.0993 [0.0928, 0.1058] &
                         +0.0648 [0.0536, 0.0760] \\
3.022 & [2.257, 3.093] & +0.1297 [0.1233, 0.1365] &
                         +0.0761 [0.0667, 0.0851] \\
4.524 & [3.932, 4.773] & +0.1258 [0.1190, 0.1327] &
                         +0.0730 [0.0641, 0.0818] \\
\bottomrule
\end{tabular*}
\endgroup
\end{table}

\subsection{Encoder-LoRA Adaptation}
\label{app:encoder_lora}
This comparison tests sender-side parameter adaptation against allocation
with a frozen codec. Only additive low-rank encoder updates are trained;
original weights, biases, normalization, RVQ codebooks, and the decoder
remain frozen. Each adapter has rank $r=8$ and scaling parameter
$\alpha=8$, with Kaiming-initialized $A$ and zero-initialized $B$.
DAC targets encoder Conv1d kernels; SpeechTokenizer targets Conv1d and
the input/recurrent matrices of its bidirectional LSTM; PhoenixCodec
targets Conv2d and GRU matrices. Equal rank does not imply equal capacity.

\begingroup\small
\setlength{\tabcolsep}{4pt}
\setlength{\LTcapwidth}{\linewidth}
\begin{longtable}{lrr}
\caption{Encoder-LoRA adapter sizes from the recorded module identities.}\label{tab:app_lora_parameters}\\
\toprule Codec & Target entries & Trainable parameters\\\midrule
\endfirsthead
\toprule Codec & Target entries & Trainable parameters\\\midrule
\endhead
DAC & 30 & 375,352\\
SpeechTokenizer & 26 & 632,888\\
PhoenixCodec & 18 & 50,040\\
\bottomrule
\end{longtable}
\endgroup

Training uses 640 source speech items with clean/noisy/reverberant views,
and a deterministic 96-view validation subset from the next 128 sources.
Three runs use seeds 20261271, 20261272, and 20261273. Each run trains
one adapter shared across rates for 8,000 AdamW updates, batch size eight,
learning rate $2\times10^{-4}$, betas $(0.9,0.95)$, no weight decay,
and gradient clipping at one. Rates cycle through the codec's operating
points. The loss combines multi-resolution STFT, waveform L1 (weight 2),
and frozen-encoder latent MSE (weight 0.02). Checkpoints minimize validation
reconstruction loss, evaluated every 400 updates; PESQ and UTMOS are not
checkpoint-selection objectives. Quantizer forward values remain unchanged,
with identity straight-through gradients. SpeechTokenizer preserves the
fixed 24-to-16-to-24 kHz resampling path.

Evaluation uses the same 1,000 test-clean utterances and serialized-byte
budgets as the named baseline. Runs are averaged, not ensembled at inference.
Table~\ref{tab:encoder_lora} reports all operating points. Differences against
Selective include the reference fallback; the Proposal contrast separates
this from ungated allocation. The archived validation includes zero-update
encoder parity, frozen-weight checks, and native decoder replay.

\begingroup\small
\setlength{\tabcolsep}{4pt}
\setlength{\LTcapwidth}{\linewidth}
\begin{longtable}{lrrrrr}
\caption{Encoder-LoRA minus each baseline in mean PESQ; three-run averages. SD is across-run standard deviation, not a confidence interval.}\label{tab:encoder_lora}\\
\toprule Codec & $\bar d$ & vs. CBR & vs. Proposal & vs. Selective & Seed SD\\\midrule
\endfirsthead
\toprule Codec & $\bar d$ & vs. CBR & vs. Proposal & vs. Selective & Seed SD\\\midrule
\endhead
DAC & 2 & +0.0396 & -0.1263 & -0.0752 & 0.0059\\
DAC & 4 & +0.0018 & -0.1287 & -0.1043 & 0.0033\\
DAC & 6 & -0.1559 & -0.2186 & -0.1802 & 0.0079\\
SpeechTokenizer & 2 & +0.1423 & +0.0135 & +0.0307 & 0.0064\\
SpeechTokenizer & 4 & +0.1751 & +0.0891 & +0.1031 & 0.0084\\
SpeechTokenizer & 6 & +0.0907 & +0.0757 & +0.0791 & 0.0107\\
PhoenixCodec & 2 & -0.0525 & -0.2339 & -0.2081 & 0.0181\\
PhoenixCodec & 3 & -0.0071 & -0.2092 & -0.1801 & 0.0196\\
PhoenixCodec & 4 & -0.0646 & -0.1869 & -0.1682 & 0.0243\\
PhoenixCodec & 5 & -0.1190 & -0.1643 & -0.1607 & 0.0302\\
\bottomrule
\end{longtable}
\endgroup

\begingroup\small
\setlength{\tabcolsep}{4pt}
\setlength{\LTcapwidth}{\linewidth}
\begin{longtable}{lrlrr}
\caption{LoRA-minus-baseline PESQ differences with pointwise 95\% paired speaker-bootstrap intervals for the three-run average. These intervals do not resample training seeds.}\label{tab:app_lora_intervals}\\
\toprule Codec & $\bar d$ & Baseline & Difference & 95\% interval\\\midrule
\endfirsthead
\toprule Codec & $\bar d$ & Baseline & Difference & 95\% interval\\\midrule
\endhead
DAC & 2 & Proposal & -0.12630 & [-0.14814, -0.10515]\\
DAC & 2 & Selective & -0.07524 & [-0.09654, -0.05440]\\
DAC & 4 & Proposal & -0.12866 & [-0.15431, -0.10373]\\
DAC & 4 & Selective & -0.10431 & [-0.12865, -0.08054]\\
DAC & 6 & Proposal & -0.21864 & [-0.25168, -0.18584]\\
DAC & 6 & Selective & -0.18015 & [-0.20556, -0.15412]\\
SpeechTokenizer & 2 & Proposal & +0.01346 & [-0.00424, +0.03227]\\
SpeechTokenizer & 2 & Selective & +0.03075 & [+0.01269, +0.04936]\\
SpeechTokenizer & 4 & Proposal & +0.08909 & [+0.06983, +0.11008]\\
SpeechTokenizer & 4 & Selective & +0.10306 & [+0.08495, +0.12262]\\
SpeechTokenizer & 6 & Proposal & +0.07568 & [+0.05590, +0.09725]\\
SpeechTokenizer & 6 & Selective & +0.07908 & [+0.06110, +0.09932]\\
PhoenixCodec & 2 & Proposal & -0.23391 & [-0.26175, -0.20638]\\
PhoenixCodec & 2 & Selective & -0.20811 & [-0.23360, -0.18297]\\
PhoenixCodec & 3 & Proposal & -0.20924 & [-0.23372, -0.18478]\\
PhoenixCodec & 3 & Selective & -0.18006 & [-0.20407, -0.15593]\\
PhoenixCodec & 4 & Proposal & -0.18693 & [-0.21470, -0.15985]\\
PhoenixCodec & 4 & Selective & -0.16821 & [-0.19586, -0.14073]\\
PhoenixCodec & 5 & Proposal & -0.16431 & [-0.19534, -0.13416]\\
PhoenixCodec & 5 & Selective & -0.16074 & [-0.19122, -0.13124]\\
\bottomrule
\end{longtable}
\endgroup

\begingroup\small
\setlength{\tabcolsep}{4pt}
\setlength{\LTcapwidth}{\linewidth}
\begin{longtable}{lrrrr}
\caption{Per-seed LoRA-minus-Selective PESQ differences; all three runs retained.}\label{tab:app_lora_seeds}\\
\toprule Codec & $\bar d$ & 20261271 & 20261272 & 20261273\\\midrule
\endfirsthead
\toprule Codec & $\bar d$ & 20261271 & 20261272 & 20261273\\\midrule
\endhead
DAC & 2 & -0.08188 & -0.07081 & -0.07305\\
DAC & 4 & -0.10561 & -0.10051 & -0.10682\\
DAC & 6 & -0.17183 & -0.18764 & -0.18099\\
SpeechTokenizer & 2 & +0.03464 & +0.03427 & +0.02334\\
SpeechTokenizer & 4 & +0.10586 & +0.10969 & +0.09363\\
SpeechTokenizer & 6 & +0.08043 & +0.08904 & +0.06778\\
PhoenixCodec & 2 & -0.19502 & -0.22878 & -0.20053\\
PhoenixCodec & 3 & -0.16162 & -0.20072 & -0.17784\\
PhoenixCodec & 4 & -0.14462 & -0.19313 & -0.16689\\
PhoenixCodec & 5 & -0.13264 & -0.19270 & -0.15688\\
\bottomrule
\end{longtable}
\endgroup

\section{Model Size and Computational Cost}
\label{app:efficiency}

\subsection{Parameter Counts and Deployment Dependencies}
\label{app:parameters}
The counts below describe the structured utility allocator only. They exclude
the frozen codec, any separate frozen reference predictor, and encoder-side
quality estimators. The three-model count includes all ensemble weights,
not a single model reused three times. UTMOS is an encoder-side dependency
even though its parameters are not trained in the proposed method; it is
not required by the receiver.

\begin{table}[htbp]
\centering\small
\caption{Structured allocator parameters from archived deployment receipts.}
\label{tab:app_parameters}
\begin{tabular}{lrr}\toprule
Codec & Single model & Three-model ensemble\\\midrule
DAC & 369,429 & 1,108,287\\
SpeechTokenizer & 369,429 & 1,108,287\\
PhoenixCodec & 281,108 & 843,324\\
\bottomrule\end{tabular}
\end{table}

\subsection{Profiling Protocol and Runtime Breakdown}
\label{app:runtime}
The archived DAC component profile uses eight source
utterances, each with clean, noisy, and reverberant views and two measured
repeats (48 observations per codec--rate cell). The short inputs are 1.2 s.
The recorded environment is an RTX 4090 workstation, not a mobile receiver.
Two additional source inputs are used for warm-up.
Initialization is excluded from steady-state measurements.
The following table reports individual recorded component medians; their
sum is not asserted to equal the median end-to-end deployment time.

\begingroup\small
\setlength{\tabcolsep}{4pt}
\setlength{\LTcapwidth}{\linewidth}
\begin{longtable}{lr}
\caption{Archived DAC short-input component profiling at $\bar d=4$, excluding UTMOS; not full current-policy end-to-end latency.}\label{tab:app_runtime}\\
\toprule Component & Median (ms)\\\midrule
\endfirsthead
\toprule Component & Median (ms)\\\midrule
\endhead
Encoder trace & 15.485\\
Prefix reconstruction & 0.174\\
Joint allocation scheduling & 100.667\\
Paired waveform decoding & 26.540\\
Mel comparison & 5.840\\
\bottomrule
\end{longtable}
\endgroup

These diagnostics differ in input length and timing boundary from the
1,000-input coordination experiment. They must not be substituted for its
receiver medians. Historical combined selector timing estimates add
separately measured components, including perceptual scoring; they are not
native end-to-end timings of the full current deployment path.
The reported profile does not establish three-codec end-to-end latency,
peak deployment memory, energy consumption, or real-time streaming behavior.
DP computation grows with utterance length and exact budget, whereas
selection additionally requires proposal/reference reconstruction and
quality scoring at the encoder.

\paragraph{DAC component costs on LRAC public test.}
Table~\ref{tab:app_dac_runtime} profiles the 1,000-input
DAC $\bar d=4$ control in
Appendix~\ref{app:coordination_results}, using four concurrent
workers on a shared host. UTMOS was timed separately on both
reconstructions. Component sums are computed per input before
taking percentiles. They exclude utterance buffering, network
transfer, and queueing, and are not end-to-end latency.

\begin{table}[hbp]
\centering
\small
\caption{DAC computation times in
milliseconds. Receiver coordination excludes waveform decoding;
the Selective receiver sum includes coordination, latent
reconstruction, and waveform decoding.}
\label{tab:app_dac_runtime}
\begin{tabular*}{\linewidth}{@{\extracolsep{\fill}}lrr@{}}
\toprule
Component & Median & 95th percentile \\
\midrule
Receiver coordination: Proposal     & 422.4 & 1,206.3 \\
Receiver coordination: Ref fallback & 411.0 & 1,176.7 \\
Receiver coordination: RLE-map      &   3.4 &     6.9 \\
Selective receiver component sum     & 425.4 & 1,201.8 \\
Selective sender component sum       & 895.0 & 2,454.8 \\
Fidelity-only sender component sum   & 865.4 & 2,416.6 \\
UTMOS scoring for both reconstructions & 30.0 &  40.1 \\
\bottomrule
\end{tabular*}
\end{table}

\Needspace{11\baselineskip}
For inputs from 3 to under 6\,s ($n=626$) and inputs of at least
6\,s ($n=374$), median Proposal receiver coordination takes
316 and 1,126\,ms, respectively. The corresponding median
backpointer storage is 5.50 and 32.05\,MiB, computed from the
DP table dimensions rather than measured as peak memory.

\paragraph{Offline DAC adaptation cost.}
The logged adaptation stages on the
original RTX 4090 workstation sum to 4\,h 36\,min 07\,s:
12\,min for training-cache generation, 19\,min 20\,s for the
two Ref fits, 33\,min 40\,s for upstream label generation,
3\,h 26\,min 08\,s for structured candidate-bank construction,
and 4\,min 59\,s for the three allocator fits. This sum
excludes base-codec training and is not a matched cost
comparison with a native variable-rate codec.

\section{Subjective Evaluation}
\label{app:subjective_evaluation}

\subsection{Study Protocol and Evaluation Materials}
\label{app:subjective_protocol}
We report the DAC, SpeechTokenizer, and PhoenixCodec panels from a
blinded, randomized MUSHRA-style listening study. Scores range from 0 to
100; panels include clean references, hidden references, and low-pass
anchors. Candidate order is randomized and method identities are hidden.
Competing reconstructions are matched in total transmitted bits.
DAC uses LRAC public clean speech; SpeechTokenizer and PhoenixCodec use
LibriSpeech test-clean. Absolute scores are not used to rank codecs across
these different materials.

The database snapshot contains 35 completed non-QA sessions. Each reported
codec has 20 panels across $\bar d\in\{2,4\}$, with seven ratings per
panel, yielding 140 ratings per method per codec. Sessions contain practice
trials, and no panel is repeated within a session. Session identifiers are
not a verification of unique participant identities. Repeated ratings
within a session must not be treated as independent listeners.

\subsection{Listening Scores and Interpretation}
\label{app:subjective_scores}

All completed non-QA sessions are retained without post-hoc listener
exclusions. Table~\ref{tab:app_listening} gives the reported codec subset;
differences are calculated before rounding.
We estimate pointwise 95\% confidence intervals
for ungated Proposal minus Ref using a crossed bootstrap over sessions
and source utterances (10,000 draws). All three intervals include zero.

\begingroup\small
\setlength{\tabcolsep}{4pt}
\setlength{\LTcapwidth}{\linewidth}
\begin{longtable}{lrrrr}
\caption{Mean listening scores across $\bar d\in\{2,4\}$;
140 ratings per method per codec.}
\label{tab:app_listening}\\
\toprule
Codec & Ref & Proposal & $\Delta$ & 95\% CI \\
\midrule
\endfirsthead
\toprule
Codec & Ref & Proposal & $\Delta$ & 95\% CI \\
\midrule
\endhead
DAC & 44.57 & 47.04 & +2.47 & $[-1.92,7.41]$ \\
SpeechTokenizer & 48.79 & 50.97 & +2.18 & $[-2.01,6.75]$ \\
PhoenixCodec & 51.63 & 54.14 & +2.51 & $[-2.40,6.86]$ \\
\bottomrule
\end{longtable}
\endgroup

\subsection{Response Quality}
\label{app:subjective_quality}
The study-wide database audit found no missing completed submissions,
out-of-range ratings, or insufficient recorded playback coverage under
its technical checks. However, hidden-reference scores were frequently
below 90. Playback coverage does not establish attentive listening, and
no post-hoc quality-based session exclusion is applied to the primary
means. The archived study-wide diagnostic is not presented as a newly
computed diagnostic restricted to the three reported codecs.
These response-quality concerns limit the strength of the listening
evidence. Pooled auxiliary preference counts are not used to support
claims about the three-codec selector.

\paragraph{Sensitivity to session screening.}
As a post-hoc check, we retain sessions with
at most 15\% of their study-wide hidden-reference scores below 90.
This leaves 4 of 35 sessions and 16 paired ratings per codec.
All screened intervals include zero
(Table~\ref{tab:app_listening_qc}); the primary means retain
all 35 sessions.

\begin{table}[hbp]
\centering
\small
\caption{Mean anchor and hidden-reference
scores before screening. For the hidden reference, parentheses give
the count below 90 out of 140 ratings. The last column gives the
screened Proposal-minus-Ref difference and its pointwise 95\%
crossed-bootstrap interval.}
\label{tab:app_listening_qc}
\begingroup
\setlength{\tabcolsep}{3pt}
\begin{tabular*}{\linewidth}{@{\extracolsep{\fill}}lcccc@{}}
\toprule
Codec & 3.5-kHz anchor & 7-kHz anchor & Hidden ref. &
Screened $\Delta$ [95\% CI] \\
\midrule
DAC & 51.03 & 69.39 & 73.14 (101/140) & $+3.81\ [-7.20,15.88]$ \\
SpeechTokenizer & 50.89 & 72.91 & 73.08 (104/140) & $-0.13\ [-11.76,12.50]$ \\
PhoenixCodec & 48.24 & 68.20 & 71.19 (103/140) & $+2.88\ [-5.50,14.88]$ \\
\bottomrule
\end{tabular*}
\endgroup
\end{table}

\paragraph{A/B judgments on accepted stimuli.}
Matching archived A/B stimuli to the frozen
test-clean selector yields 34 judgments per codec from 17 sessions
and 10 utterances. Proposal/tie/Ref counts are 8/21/5 for DAC,
7/18/9 for SpeechTokenizer, and 9/18/7 for PhoenixCodec.
For the Proposal preference rate minus the Ref preference rate,
pointwise 95\% crossed-bootstrap intervals are $[-25.0,47.5]$,
$[-50.0,35.7]$, and $[-33.3,47.2]$ percentage points, respectively.
This stratified subset does not estimate population-wide preference
for deployed Selective.

\end{document}